\documentclass{article}

\PassOptionsToPackage{numbers, compress}{natbib}

\usepackage[main, final]{neurips_2026}

\usepackage[utf8]{inputenc}
\usepackage[T1]{fontenc}
\usepackage{hyperref}
\usepackage{url}
\usepackage{booktabs}
\usepackage{amsfonts}
\usepackage{nicefrac}
\usepackage{microtype}

\usepackage{amsmath}
\usepackage{graphicx}
\usepackage{wrapfig}
\usepackage{multirow}
\usepackage[table]{xcolor}
\usepackage{array}
\usepackage{subcaption}
\usepackage{setspace}
\definecolor{customgray}{RGB}{240,240,240}
\usepackage{algorithm}
\usepackage{algorithmic}

\title{WavNAF: Learning Wave Propagation Priors for Neural Acoustic Fields}

\author{%
  Taeho Kim \\
  Sungkyunkwan University \\
  \texttt{kth0522@skku.edu} \\
  \And
  Hyunjun Kim \\
  Sungkyunkwan University \\
  \texttt{arith@skku.edu} \\
  \And
  MinKyu Lee \\
  Sungkyunkwan University \\
  \texttt{bluelati98@skku.edu} \\
  \AND
  SuBeen Lee \\
  Sungkyunkwan University \\
  \texttt{leesb7426@skku.edu} \\
  \And
  Inkyu An\thanks{Co-corresponding authors} \\
  Kookmin University \\
  \texttt{inkyu.an@kookmin.ac.kr} \\
  \And
  Jae-Pil Heo\footnotemark[1] \\
  Sungkyunkwan University \\
  \texttt{jaepilheo@skku.edu} \\
}

\begin{document}

\maketitle

\begin{abstract}
Room acoustics modeling requires capturing intricate wave phenomena beyond direct sound propagation, including reflections, refractions, and diffractions.
Recent neural acoustic synthesis methods have progressively incorporated richer scene representations and physics-informed priors, yet typically learn acoustic behavior without considering wave propagation dynamics, which inherently capture diffraction and interference phenomena.
We propose WavNAF, a framework that bridges wave dynamics and neural acoustic modeling by leveraging Finite-Difference Time-Domain~(FDTD) simulations, which solve the wave equation on discrete spatiotemporal grids to capture these phenomena.
However, full-scale FDTD is computationally prohibitive under CFL stability constraints.
Inspired by traditional acoustic scale models, WavNAF constructs a geometry-preserving, scaled digital replica from NeRF-derived scene geometry and acoustically probes it with temporally compressed FDTD simulation.
The resulting pressure maps are encoded not as direct full-scale Room Impulse Response~(RIR) estimates, but as compressed-domain wave signatures that provide the neural acoustic field with a structured inductive bias beyond static geometry.
To bridge the mismatch between these scaled simulation features and full-scale acoustic responses, we introduce a Neural Acoustic Scaling Module that adaptively recalibrates pressure-map features for full-scale RIR prediction.
Experiments show that WavNAF yields consistent gains over prior neural baselines across standard acoustic metrics. \footnote{project page: \url{https://kth0522.github.io/WavNAF_project_page/}}
\end{abstract}

\begin{figure*}[h!]
  \centering
  \includegraphics[
    width=\textwidth,
    clip
  ]{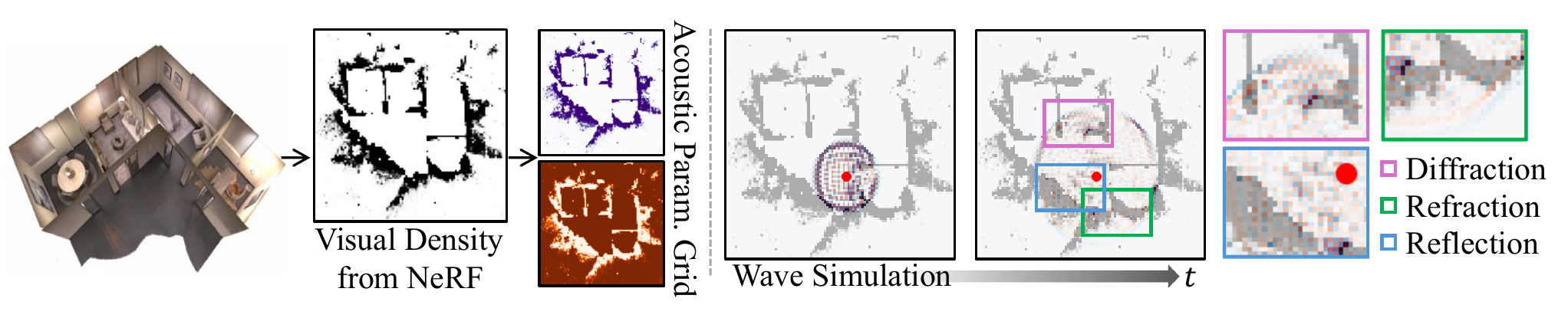}
  \vspace{-0.4cm}
  \caption{
    WavNAF converts a NeRF-derived visual density grid into approximate 2D acoustic parameter grids for scaled FDTD probing.
    The resulting pressure maps provide source-dependent wave-propagation signatures beyond static geometry and are used as conditioning signals rather than direct full-scale RIR estimates.
  }
  \vspace{-0.1cm}
  \label{fig:hook_fig}
\end{figure*}

\section{Introduction}

\vspace{-0.15cm}

Room acoustics modeling requires capturing wave phenomena beyond direct sound propagation, including reflections, refractions, and diffractions.
Recent neural acoustic synthesis methods have incorporated richer scene representations and physics-informed priors to improve acoustic realism~\citep{baseline_avnerf, baseline_naf, baseline_inras, baseline_neraf, avdar, avr, pavas}.
However, they typically rely on static scene representations, visual observations, or geometric propagation paths, without explicitly exposing source-dependent wave-propagation dynamics such as diffraction-like spreading and interference.

To address this, we propose WavNAF, a framework that augments neural acoustic fields with wave-propagation cues from Finite-Difference Time-Domain~(FDTD) simulation~\citep{FDTDorigin}.
FDTD evolves pressure and velocity fields according to the wave equation, producing pressure maps that reveal structured propagation patterns such as wavefront evolution, interference, and multi-order boundary interactions.
Since full-scale FDTD is computationally prohibitive under CFL stability constraints~\citep{CFLcondition}, WavNAF instead follows the logic of acoustic scale modeling~\citep{acoustic_scale_1, acoustic_scale_2, acoustic_scale_3}: it constructs a geometry-preserving scaled digital replica from NeRF-derived scene geometry~\citep{nerf} and probes it with short FDTD rollouts.
The resulting pressure maps are not used as direct full-scale RIR estimates, but as compressed-domain wave-propagation signatures that provide source-dependent conditioning beyond static geometry.

WavNAF consists of three components: a NeRF-derived scaled acoustic replica with approximate acoustic parameters, a pressure-map encoder that extracts wave-propagation features, and a Neural Acoustic Scaling Module that recalibrates these compressed-domain features for full-scale RIR prediction.
This formulation allows WavNAF to exploit structured wave cues from tractable simulations while leaving scale-, material-, and dimensionality-related discrepancies to the learned acoustic field.

\vspace{-5pt}
\section{Related Work}
\vspace{-8pt}
\noindent\textbf{Implicit Neural Representations}
Early neural methods utilized implicit representations to model room acoustics.
Neural Acoustic Fields~(NAF)~\citep{baseline_naf} directly mapped emitter-listener positions to impulse responses, enabling continuous spatial interpolation but with limited geometry awareness.
INRAS~\citep{baseline_inras} enhanced this by sampling bounce points from scene meshes for geometry-aware inference.
However, these methods remain limited to approximating coarse reverberation without capturing wave physics such as diffraction and interference.

\noindent\textbf{Image-guided Acoustic Modeling}
Visual information has been utilized to condition acoustic synthesis models.
AV-NeRF~\citep{baseline_avnerf} and NACF~\citep{nacf} employ intermediate visual renderings and bounce points from 3D meshes to inform acoustic predictions.
While these approaches improve acoustic realism through visual scene context, relying on observations from specific viewpoints limits their ability to capture acoustic interactions beyond the rendered views.

\noindent\textbf{Explicit Spatial Acoustic Representations}
Recent work leverages explicit 3D scene representations for acoustic modeling.
AV-GS~\citep{baseline_avgs} employs Gaussian Splatting~\citep{3dgs} with audio-guidance parameters, while NeRAF~\citep{baseline_neraf} utilizes volumetric features from NeRF~\citep{nerf}.
However, these approaches encode static scene geometry without considering dynamic sound-geometry interactions, limiting their ability to capture complex wave phenomena.

\noindent\textbf{Ray-based Acoustic Modeling}
Ray-based approaches model sound as rays using geometrical acoustics principles.
SOAF~\citep{soaf} and AVR~\citep{avr} model acoustic occlusion within volumetric frameworks, while AV-DAR~\citep{avdar} and $\pi$-AVAS~\citep{pavas} explicitly compute reflection paths through beam/ray tracing.
However, the ray assumption inherently limits capturing wave phenomena such as diffraction and interference, motivating wave-based approaches where these behaviors naturally arise from the underlying physics.

\begin{figure*}
  \centering
  \includegraphics[width=\textwidth]{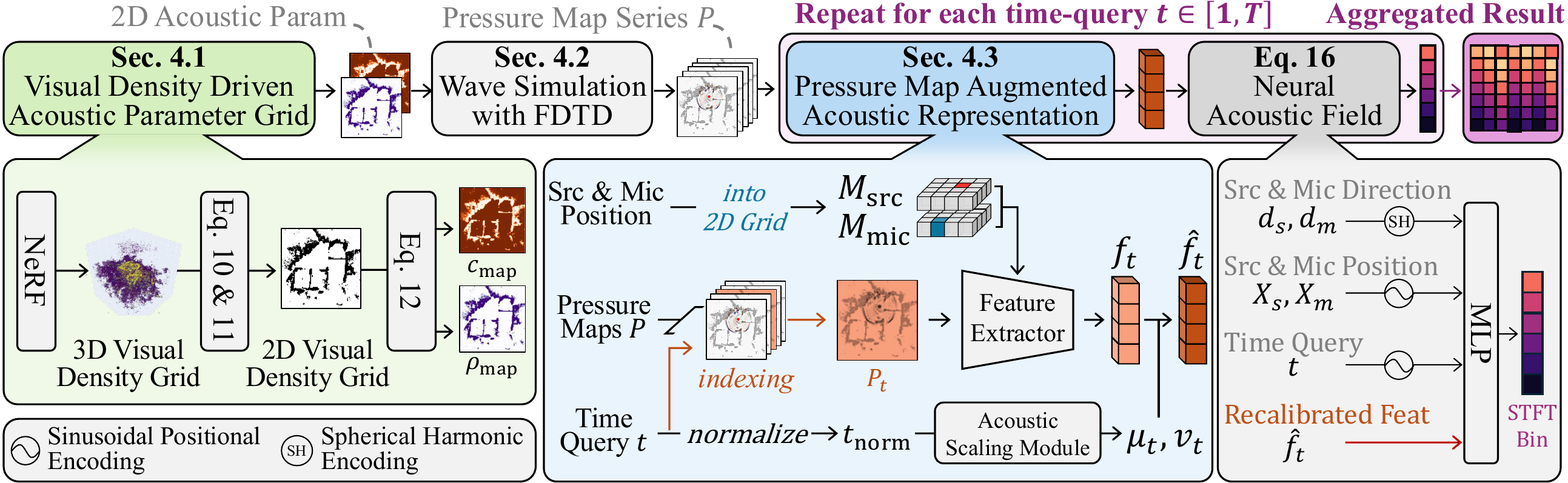}
  \caption{\textbf{Overview of WavNAF.}
A 3D voxel density grid is first generated via NeRF and converted into 2D acoustic parameter grids. Using these grids, we simulate acoustic pressure maps through FDTD wave simulation. For a given time query, the corresponding pressure map is combined with one-hot encoded source and microphone positions, then processed by a feature extractor and scaled by our neural acoustic scaling module. Finally, an MLP predicts the STFT magnitude of the room impulse response from these scaled features.}
\vspace{-10pt}
  \label{fig:main_fig}
\end{figure*}

\vspace{-5pt}
\section{Background}
\vspace{-5pt}
\label{sec:background}
\subsection{FDTD Wave Simulation}
\vspace{-5pt}

The wave equation is the fundamental partial differential equation governing how acoustic pressure evolves through space and time.
Crucially, solving this equation inherently captures complex wave phenomena, including diffraction around obstacles, interference between wavefronts, and multi-order reflections, without requiring explicit modeling of each effect.
The acoustic wave equation is formulated as~\citep{kowalczyk2009room}:
\vspace{-5pt}
\begin{equation}
    \frac{\partial{^2p}}{\partial{t^2}}=c^2\nabla{^2p}+f(X,t), \label{eq:wave_equation}
\end{equation}
where $p(X,t)$ is acoustic pressure at spatial position $X=(x,y,z)$ and time $t$, $c$ is the speed of sound, and $f(X, t)$ is the acoustic source term.

\noindent\textbf{Discretization and Computational Scheme}
For computational efficiency, the wave equation can be solved in two dimensions using FDTD schemes~\citep{hamiltonFDTD}.
The simulation domain is discretized into a spatial grid with indices $(i,j)$ along the $x$ and $y$ axes, and time is discretized into steps indexed by $n$.
The simulation iteratively updates pressure $p^n$ and velocity $\mathbf{v}^n=(v^n_x,v^n_y)$ through the following steps (detailed derivation in Appendix~\ref{appendix:fdtd_derivation}).

First, pressure gradients are computed via finite differences:
\vspace{-3pt}
\begin{equation}
    \nabla p \approx \left( \frac{p_{i+1,j}-p_{i,j}}{\Delta{x}},\; \frac{p_{i,j+1}-p_{i,j}}{\Delta{y}} \right). \label{eq:pressure_gradient}
\end{equation}
The velocity field is then updated using these gradients:
\begin{equation}
    v_x^{n+1}=v_x^n-\frac{\Delta{t}}{\rho_{i,j}}\frac{\partial{p}}{\partial{x}},\quad
    v_y^{n+1}=v_y^n-\frac{\Delta{t}}{\rho_{i,j}}\frac{\partial{p}}{\partial{y}} \label{eq:velocity_update}
\end{equation}
\vspace{-3pt}
Next, the velocity divergence is computed:
\begin{equation}
    \nabla \cdot \mathbf{v} \approx \frac{v_{x,i,j}-v_{x,i-1,j}}{\Delta{x}}+\frac{v_{y,i,j}-v_{y,i,j-1}}{\Delta{y}}.\label{eq:velocity_divergence}
\end{equation}
\vspace{-3pt}
Finally, the pressure field is updated:
\begin{equation}
    p^{n+1} = p^n - \rho_{i,j} c_{i,j}^2\Delta t (\nabla \cdot \mathbf{v}),\label{eq:pressure_update}
\end{equation}
where $\rho_{i,j}$ and $c_{i,j}$ denote acoustic density and speed of sound at grid cell $(i,j)$, enabling spatially varying acoustic properties.

\noindent\textbf{CFL Condition for Stability}
To ensure numerical stability and convergence, the Courant-Friedrichs-Lewy~(CFL) condition~\citep{CFLcondition} must be satisfied. This condition constrains the time step $\Delta t$ relative to spatial discretization $\Delta x$ and $\Delta y$, preventing numerical instabilities and maintaining physically accurate wave propagation. For anisotropic grids, where $\Delta x \ne \Delta y$, the CFL condition is:
\begin{equation}
    \Delta t \le \frac{{\Delta x}{\Delta y}}{c\sqrt{{\Delta x^2}+{\Delta y^2}}}.
\end{equation}
We choose the simulation step size as the maximum permissible value under this CFL condition, denoted as $\Delta t_\text{CFL}$.

\vspace{-5pt}
\subsection{Acoustic Scale Model}
\label{sec: Acoustic Scale Model}
\vspace{-5pt}

An acoustic scale model is a reduced physical replica of a full-scale room or auditorium used to study its acoustic behavior under controlled scaled conditions~\citep{acoustic_scale_2, acoustic_scale_3, roomacoustics}.
Its foundation is ideal acoustic similarity: for the lossless wave equation, proportional scaling of space and time, e.g., \(p_\lambda(X,t)=p(X/\lambda,t/\lambda)\), preserves the form of wave propagation when the source and boundary conditions are scaled consistently.
This principle allows measurements in a miniature room to approximate the behavior of the original full-scale space after appropriate scale conversion~\citep{acoustic_scale_2, acoustic_scale_3}.

In practice, however, a physical scale model is better understood as a geometry-preserving acoustic replica than as a perfectly material-identical copy.
Room layout and major wave-structure interactions are preserved under a controlled reduction ratio, while scale-dependent effects such as surface absorption, air attenuation, source/receiver responses, and frequency-dependent material behavior are only approximately matched through material selection, calibration, or correction~\citep{acoustic_scale_1, acoustic_scale_2, acoustic_scale_3}.
These residual mismatches are not uniform over time: early propagation is largely governed by geometric similarity, whereas late reverberation accumulates repeated boundary interactions, absorption, scattering, and attenuation errors.
Consequently, practical scale-model studies cannot rely on raw proportional scaling alone, especially for the reverberant tail~\citep{acoustic_scale_1, acoustic_scale_3}.

WavNAF transfers this scale-model perspective to a digital and learning-based setting.
Instead of fabricating a physical miniature, we construct a NeRF-derived digital acoustic scale model: a geometry-preserving, normalized replica whose approximate acoustic parameters induce spatial contrasts for wave propagation.
A short FDTD probe in this scaled domain produces pressure maps, which we encode as compressed-domain wave-propagation signatures rather than using them as direct full-scale RIR estimates~\citep{FDTDorigin, hamiltonFDTD, kowalczyk2009room}.
These signatures provide structured cues about source-scene interactions, such as wavefront evolution, occlusion, boundary interaction, and diffraction-like spreading.
This use of imperfect but structured simulation signals is aligned with physics-guided machine learning~\citep{jia2021physics}. WavNAF later introduces a learned acoustic scaling stage to relate the encoded compressed-domain signatures to full-scale RIR representations under supervision.
\section{Method}
\vspace{-5pt}

We propose \textbf{WavNAF}, a framework that integrates physics-informed wave propagation priors into neural RIR estimation through FDTD simulations (Figure~\ref{fig:main_fig}). WavNAF derives acoustic parameters from visual scene geometry (Section~\ref{sec: Acoustic Parameter Grid}), performs FDTD simulations to generate pressure maps capturing complex wave phenomena (Section~\ref{sec: FDTD wave simulation}), and employs an efficient Neural Acoustic Scaling Module to transform compressed simulations into full-scale RIRs (Section~\ref{sec: Neural Acoustic Field}). This approach enables high-fidelity acoustic modeling while maintaining computational efficiency.

\begin{figure*}
  \centering
  \includegraphics[width=\textwidth]{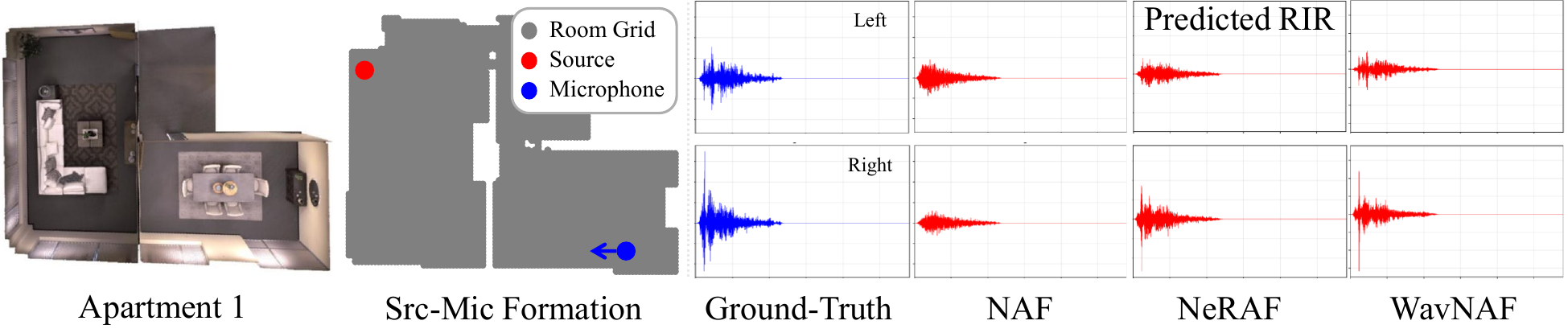}
  \vspace{-0.5cm}
  \caption{\textbf{Visualization of predicted RIRs in Apartment 1 of SoundSpaces.} Distant room setups are particularly challenging as sound must diffract through doorways and undergo multiple reflections before reaching the receiver. WavNAF better preserves the early stage spike characteristics, reflecting more accurate wave propagation behavior. Additional examples are provided in Appendix~\ref{sec:RIR_visualization}}
  \label{fig:rir_compact}
  \vspace{-0.5 cm}
\end{figure*}

\begin{figure*}
  \centering
  \includegraphics[width=\textwidth]{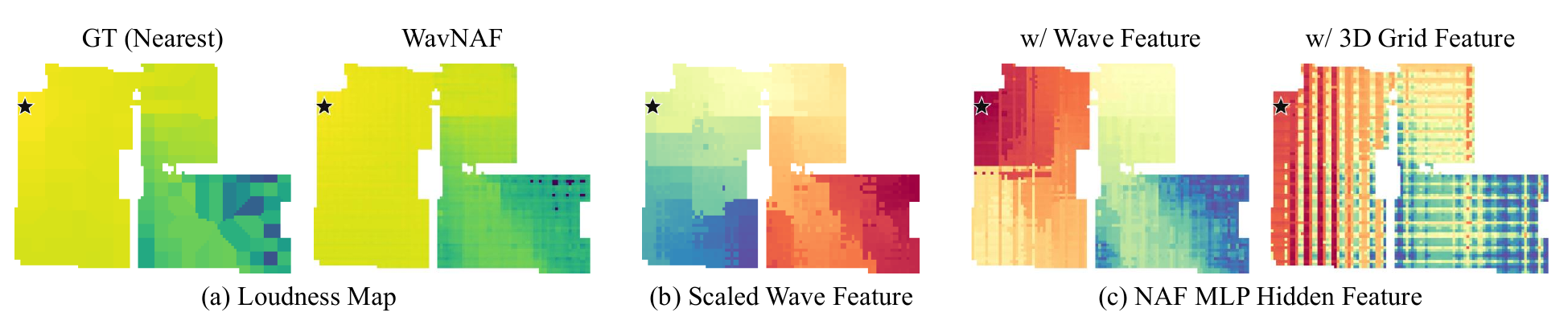}
  \vspace{-0.6cm}
\caption{\textbf{Loudness maps and learned acoustic representations.}
(a) Nearest-receiver ground-truth and WavNAF-predicted loudness maps (brighter means louder). (b) Recalibrated wave features \(\hat{f}_t\). (c) Last hidden-layer features of the NAF with wave or static 3D grid conditioning. In (c), wave conditioning reveals diffraction-like patterns resembling those in the ground-truth loudness map (a), whereas static grid conditioning shows horizontal and vertical stripe patterns. Colors in (b,c) are assigned independently using 1D t-SNE~\cite{tsne} and are not comparable across panels. Stars mark the sound source.}
  \label{fig:vis_loudness_and_feature}
  \vspace{-0.3 cm}
\end{figure*}

\vspace{-10pt}
\subsection{Acoustic Parameter Grid}
\label{sec: Acoustic Parameter Grid}
\vspace{-5pt}

To perform acoustic wave simulations with the FDTD method, each grid cell must define essential acoustic parameters describing local sound speeds and densities.
However, these acoustic parameters are generally not directly available.
To address this, we leverage NeRF to obtain spatially varying acoustic density information from visual data.

\noindent\textbf{Neural Radiance Field}
The scene is represented by an $N^3$ voxel grid, with coordinates normalized to the range $[0, 1]$ using scene contraction~\citep{mipnerf360}, as implemented in Nerfacto~\citep{nerfacto}.
NeRF encodes scene structures through a learned volumetric density function $\sigma (X)$. Querying this visual density at discrete spatial coordinates produces a density grid, which is used to define local acoustic parameters within our FDTD simulation.

\noindent\textbf{Conversion from Visual Density Field to Acoustic Parameters.}
The NeRF density \(\sigma(\mathbf{u})\) is defined over continuous normalized scene coordinates \(\mathbf{u}\in[0,1]^3\).
To construct a discrete acoustic grid, we first query this density at voxel locations \(\mathbf{u}_{i,j,k}\), yielding \(\sigma_{i,j,k}=\sigma(\mathbf{u}_{i,j,k})\).
We then convert the sampled density grid into alpha values:
\begin{equation}
    \alpha_{\mathrm{3D}}[i,j,k]
    =
    1-\exp(-\sigma_{i,j,k}\cdot\delta),
\end{equation}
where \(\delta\) is a small positive constant set to \(10^{-2}\).

To obtain a 2D alpha map around the microphone height, we first convert the continuous microphone height \(z_{\mathrm{mic}}\) into a discrete voxel index
\(k_{\mathrm{mic}}=\mathrm{round}(z_{\mathrm{mic}}(N-1))\).
We then apply max pooling over a vertical index window:
\begin{equation}
    \alpha_{\mathrm{2D}}[i,j]
    =
    \max_{k\in\mathcal{K}_{\mathrm{mic}}}
    \alpha_{\mathrm{3D}}[i,j,k],
    \quad
    \mathcal{K}_{\mathrm{mic}}
    =
    \{k: |k-k_{\mathrm{mic}}|\leq \Delta k_z\},
\end{equation}
where indices are clipped to the valid range \([0,N-1]\).
We use \(\Delta k_z=2\) voxels in all experiments.
This operation captures dominant local geometric boundaries around the receiver plane, yielding a compact 2D layout for the subsequent scaled wave simulation.

The resulting 2D alpha grid \(\alpha_{\mathrm{2D}}\in\mathbb{R}^{N\times N}\) is then mapped to acoustic parameter grids:
\vspace{-0.5pt}
\begin{equation}
    \begin{gathered}
    \label{eq:acoustic_grid}
    c_{\mathrm{map}}[i,j]
    =
    c_{\mathrm{min}}+(c_{\mathrm{max}}-c_{\mathrm{min}})(1-\alpha_{\mathrm{2D}}[i,j]),
    \quad
    \rho_{\mathrm{map}}[i,j]
    =
    \rho_{\mathrm{air}}(1+\alpha_{\mathrm{2D}}[i,j]),
    \end{gathered}
\end{equation}
where \(c_{\mathrm{max}}=343\) m/s, \(c_{\mathrm{min}}=0.9\cdot c_{\mathrm{max}}\), and \(\rho_{\mathrm{air}}=1.21~\mathrm{kg/m^3}\).

We do not intend this mapping to recover physically exact material parameters from visual density.
Instead, following the acoustic scale-modeling perspective in Section~\ref{sec: Acoustic Scale Model}, it provides an approximate acoustic parameterization for generating geometry-conditioned wave-propagation signatures in a tractable scaled domain.
Table~\ref{tab:cmin_cmax_ablation} further shows that WavNAF remains robust across a range of \(c_{\mathrm{min}}/c_{\mathrm{max}}\) ratios, suggesting that the benefit mainly arises from the wave-structured prior induced by the FDTD update rules rather than from exact parameter fidelity.
\subsection{FDTD Wave Simulation}
\label{sec: FDTD wave simulation}
\vspace{-5pt}

\begin{algorithm}[t]
    \caption{Acoustic Wave Simulation with FDTD}
    \label{alg:FDTD}
    \begin{algorithmic}
    \small
        \STATE {\bfseries Input:} Acoustic parameters $c, \rho, \gamma_s \in \mathbb{R}^{N \times N}$; source position $(x_{\text{src}}, y_{\text{src}}) \in [0,1]^2$; grid size $\Delta x, \Delta y$; time step $\Delta t$; initial amplitude $A_0$; global damping $\gamma_g$; frames $T$; step interval $m$
        \STATE {\bfseries Output:} Pressure map series $P \in \mathbb{R}^{T \times N \times N}$
        \STATE Initialize $p^{(0)}, v_x^{(0)}, v_y^{(0)} \in \mathbb{R}^{N \times N} \leftarrow 0$
        \STATE $i \leftarrow \text{round}(x_{\text{src}} \cdot (N-1))$, \quad $j \leftarrow \text{round}(y_{\text{src}} \cdot (N-1))$
        \STATE $p^{(0)}[i,j] \leftarrow A_0$, \quad $k \leftarrow 0$
        \FOR{$n = 1$ {\bfseries to} $T \times m$}
            \STATE $\nabla p \leftarrow \textsc{Gradient}(p^{(n-1)})$ \hfill $\triangleright$ Eq.~\ref{eq:pressure_gradient}
            \STATE $v^{(n)} \leftarrow \textsc{UpdateVelocity}(v^{(n-1)}, \nabla p)$ \hfill $\triangleright$ Eq.~\ref{eq:velocity_update}
            \STATE $\nabla \cdot v^{(n)} \leftarrow \textsc{Divergence}(v^{(n)})$ \hfill $\triangleright$ Eq.~\ref{eq:velocity_divergence}
            \STATE $p^{(n)} \leftarrow \textsc{UpdatePressure}(p^{(n-1)}, \nabla \cdot v^{(n)})$ \hfill $\triangleright$ Eq.~\ref{eq:pressure_update}
            \STATE $p^{(n)}, v^{(n)} \leftarrow \textsc{ApplyDamping}(p^{(n)}, v^{(n)})$ \hfill $\triangleright$ Eq.~\ref{eq:sponge}
            \IF{$n \mod m = 0$}
                \STATE $P[k] \leftarrow p^{(n)}$, \quad $k \leftarrow k + 1$
            \ENDIF
        \ENDFOR
        \STATE {\bfseries return} $P$
    \end{algorithmic}
\end{algorithm}

Based on the acoustic parameter grids from Section~\ref{sec: Acoustic Parameter Grid}, we simulate wave propagation using the Finite-Difference Time-Domain~(FDTD) method. This simulation scheme iteratively updates the pressure and velocity fields to capture complex acoustic behaviors, as detailed in Algorithm~\ref{alg:FDTD}. The spatial grid resolution is set to $N \times N$.
The normalized coordinate space from Section~\ref{sec: Acoustic Parameter Grid} enables the simulation to handle diverse room sizes and aspect ratios in a unified manner.
To determine the physical grid cell sizes $\Delta x, \Delta y$, we first empirically align audio sensor positions~(i.e., source and microphone) to the normalized scene geometry. This alignment yields a normalization factor representing the full extent of the simulation domain in each spatial axis. We then compute $\Delta x$ and $\Delta y$ by dividing these spatial extents by the grid resolution $N$.

While the acoustic wave equation is theoretically scale-invariant under proportional spatial-temporal scaling, directly simulating full-scale wave behavior is computationally expensive. We therefore use the normalized scene as a tractable scaled probing domain, preserving coarse geometry while leaving scale-, material-, and dimensionality-related discrepancies to the learned acoustic field.

To mitigate boundary artifacts and emulate realistic wave energy dissipation, we introduce two damping mechanisms.
Our simulation domain is finite, yet the boundaries should ideally represent open space extending to infinity rather than physical walls. Without proper treatment, waves reaching these computational boundaries produce spurious reflections that are artifacts of the finite domain, not real acoustic phenomena.
To address this, we apply a sponge layer~\citep{spongelayer} that introduces spatially varying damping near the simulation boundaries. Waves entering the sponge layer experience rapid attenuation, effectively absorbing them before they can reflect back into the simulation domain. The damping coefficient $\gamma_\text{s}(i,j)$ transitions smoothly from a minimum 0.9 at the boundary to 1.0 toward the interior.
Second, a global damping factor $\gamma_\text{g} = 0.99$ is uniformly applied across the domain to model natural air attenuation.
These two damping mechanisms are combined at each timestep as follows:
\vspace{-5pt}
\begin{equation}
    \begin{gathered}
    \label{eq:sponge}
    p_{i,j}^{(n)} \leftarrow p_{i,j}^{(n)} \cdot \gamma_\text{s}(i,j) \cdot \gamma_\text{g},
    \quad\quad
    v_{i,j}^{(n)} \leftarrow v_{i,j}^{(n)} \cdot \gamma_\text{s}(i,j) \cdot \gamma_\text{g}.
    \end{gathered}
\end{equation}
\vspace{-10pt}

The resulting sequence of pressure maps $P \in \mathbb{R}^{T \times N \times N}$ provides source-dependent wave-structured signatures, which are used as physics-guided conditioning signals for the neural acoustic field.

\subsection{Neural Acoustic Field}
\label{sec: Neural Acoustic Field}
\vspace{-5pt}

We leverage pressure maps from wave simulations as physically-informed priors for neural RIR estimation, enabling the model to learn representations that capture intricate wave phenomena.

The FDTD probe is intentionally short and scaled: its pressure maps are not direct samples of the target RIR timeline, but compressed-domain signatures of source-scene wave interactions. We therefore introduce a Neural Acoustic Scaling Module that learns a time-conditioned feature recalibration, mapping these low-fidelity wave signatures into conditioning features suitable for full-scale RIR prediction.

\noindent\textbf{Wave Feature from Pressure Map for Learning Wave Propagation Prior}

\begin{wrapfigure}{r}{0.5\textwidth}
    \centering
    \vspace{-15pt}
    \includegraphics[width=\linewidth]{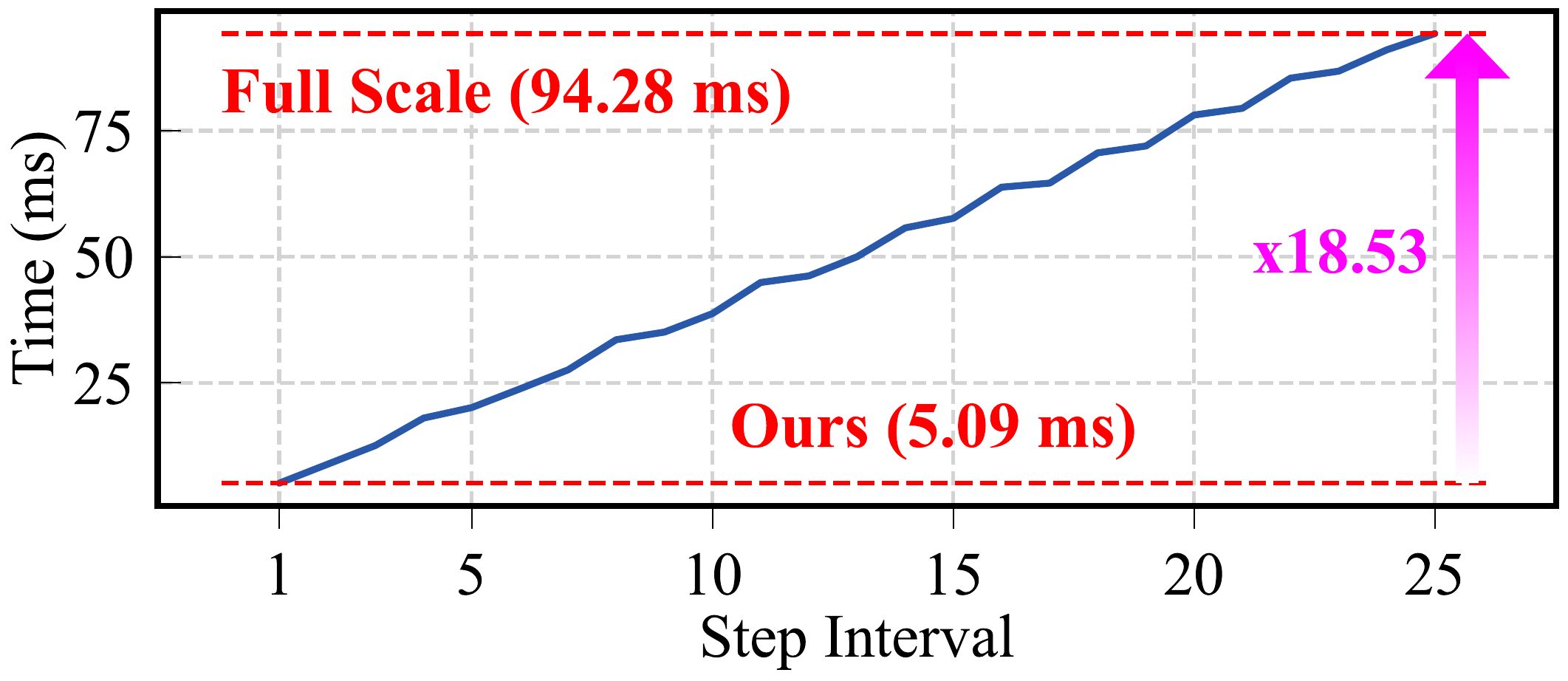}
    \vspace{-10 pt}
    \caption{\textbf{Wave simulation computational cost per step interval.}
    Full-scale simulation leads to significant time overhead, while our acoustic scaling enables an order of magnitude faster inference.}
    \label{fig:simulation_time}
\end{wrapfigure}

Given a time query $t \in [1,T]$, where $T$ is the total number of STFT time bins, we select the pressure map $P_t \in \mathbb{R}^{N \times N}$ from generated pressure map series $P$. Additionally, one-hot encoded positional maps $M_\text{src}, M_\text{mic} \in \mathbb{R}^{N \times N}$ for source and microphone positions are concatenated as follows:
\begin{equation}
    I_t = [P_t, M_\text{src}, M_\text{mic}].
\end{equation}
Crucially, the feature extraction network $F_{\theta}$ processes this input to learn representations $f_t = F_{\theta}(I_t)$ that serve as wave propagation priors, derived purely from pressure patterns without any explicit scene geometry information. The network learns these acoustic priors solely from the pressure map that inherently encodes wave phenomena such as diffraction, interference, and multi-order reflections. This design choice is intentional: we aim to demonstrate that wave physics itself, as captured in pressure distributions, provides valuable priors for acoustic field learning beyond simple geometric structure.

\noindent\textbf{Neural Acoustic Scaling Module.}
Following Section~\ref{sec: Acoustic Scale Model}, FDTD pressure-map features are treated as compressed-domain wave signatures rather than direct full-scale RIR estimates.
We recalibrate them using a FiLM-style time-conditioned affine modulation~\citep{perez2018film}:
\begin{equation}
    \hat{f}_t = \mu_t \odot f_t + \nu_t,
\end{equation}
where $\mu_t=\mathrm{MLP}_{\mu}(t_\text{norm})$ and $\nu_t=\mathrm{MLP}_{\nu}(t_\text{norm})$.
Here, the modulation learns a cross-scale correction from compressed FDTD wave signatures to features suitable for full-scale RIR prediction.

\noindent\textbf{Neural Impulse Response Estimation}
We predict impulse responses by directly estimating their STFTs with a unified feature-fusion MLP.
\begin{equation}
    \text{NAF}(\hat{f_t}, X_\text{mic}, d_\text{mic}, X_\text{src}, d_\text{src}, t_\text{norm}) \rightarrow  \hat{s_t} \in \mathbb{R}^{C \times F},
\end{equation}
where $\hat{s_t}$ represents the STFT magnitude spectrum at time $t$, with $C$ denoting the number of audio channels and $F$ the number of frequency bins.
Given microphone and source positions $X_\text{mic}, X_\text{src}$ and orientations $d_\text{mic}, d_\text{src}$, we apply sinusoidal positional encoding to position $X$ and time $t_\text{norm}$, spherical harmonic encoding for direction $d$.
Then, all elements including the pressure map feature $\hat{f}_t$ are concatenated into a single vector. This vector is processed by a feature-fusion MLP, similar to previous work~\citep{baseline_neraf}, to predict the single STFT time bin $\hat{s_t}$. By iterating over all $T$ queries, we assemble the full STFT $\hat{S} \in \mathbb{R}^{C \times F \times T}$.
Finally, the Griffin-Lim algorithm~\citep{griffin_lim_1, griffin_lim_2} reconstructs the full-scale waveform RIR form $\hat{S}$.
Figure~\ref{fig:vis_loudness_and_feature} visualizes the recalibrated wave features, the resulting hidden representations of the NAF, and the predicted loudness maps. Their qualitative characteristics are discussed in Section ~\ref{sec:ablation_study}.

\subsection{Learning Objective}
\vspace{-5pt}

Following prior works~\citep{baseline_avnerf, baseline_neraf}, we train the visual model for sufficient iterations to establish a stable geometric encoding before incorporating acoustic model training. The loss function of visual model $\mathcal{L}_\text{V}$ is the same as original NeRF~\citep{nerf}:
\begin{equation}
    \mathcal{L}_\text{V} = ||C(r)-\hat{C}(r)||^2_2,
\end{equation}
where $C(r)$ is the ground-truth pixel color and $\hat{C}(r)$ is the rendered color at the ray $r$.
Following the previous work~\citep{baseline_neraf}, we use a combination of spectral loss $\mathcal{L_\text{SL}}$~\citep{stfterror} and spectral convergence loss $\mathcal{L}_\text{SC}$~\citep{spectral_convergence_loss} as our audio loss $\mathcal{L}_\text{A}$:
\begin{equation}
    \begin{gathered}
    \!
    \mathcal{L}_\text{SL}= \left\lVert \log(|S|+\epsilon)-\log(|\hat{S}|+\epsilon) \right\rVert_2^2,
    \quad
    \mathcal{L}_\text{SC}= \frac{\lVert |S|-|\hat{S}|\rVert_{F}}{\lVert|S|\rVert_F},
    \\
    \mathcal{L}_{\text{A}} = \lambda_\text{SL}\mathcal{L}_\text{SL} + \lambda_\text{SC}\mathcal{L}_\text{SC},
    \end{gathered}
\end{equation}
where $S$ is the ground-truth STFT, $\hat{S}$ is the predicted STFT, $\lVert.\rVert_F$, $\lVert.\rVert_2$ denotes Frobenius norm and L2 norm and $\epsilon=10^{-3}$.
The final learning objective $\mathcal{L}$ can be formulated as:
\begin{equation}
    \mathcal{L}=\mathcal{L}_\text{V} + \lambda_\text{A}\mathcal{L}_\text{A}.
\end{equation}

\vspace{-20pt}
\section{Experiments}
\vspace{-5pt}
\subsection{Experimental Settings}
\vspace{-5pt}
\subsubsection{Dataset}
\vspace{-5pt}
Following prior works~\citep{baseline_inras, baseline_neraf, baseline_avgs}, we compare our method against baselines on top of representative benchmarks specified below.

\noindent\textbf{SoundSpaces}~\citep{dataset_soundspace}
is a synthetic 3D acoustic simulator that provides stereo RIR~(for discrete head orientations: 0, 90, 180, and 270) at the receiver positions of a 2D spatial grid. We follow our baselines~\citep{baseline_naf, baseline_inras, baseline_neraf, baseline_avnerf, baseline_avgs} and employ 6 selected~\citep{dataset_replica} indoor scenes with varying degrees of complexity:
2 scenes with a single rectangular room;
2 scenes with a single non-rectangular room;
and 2 scenes with a complex layout with multiple rooms. We use the same train/test splits as prior work~\citep{baseline_avnerf, baseline_avgs, baseline_neraf}.

\noindent\textbf{Real Acoustic Fields~(RAF)}~\citep{dataset_raf}
is a multimodal real-world 3D RIR dataset consisting of 6DoF pose tracking data with quality RIR annotations and dense multiview images.
Acoustic data are collected via a loudspeaker and a microphone system~(earful tower) placed at multiple locations for RIR estimation, and visual data are captured with a camera rig~(eyeful tower) for multiview image synthesis.
RAF has two scenes: Furnished Room and Empty Room, which share the same room but differ in furniture.

\begin{table}[t]
    \setlength{\tabcolsep}{7pt}
    \centering
    \caption{\textbf{Quantitative comparison with state-of-the-art methods on SoundSpaces and RAF datasets.} Lower values of T60, C50, EDT, and STFT error ($\downarrow$) indicate higher RIR quality. Checkmarks (\checkmark) in the GT column denote methods using ground-truth mesh information.}
    \label{tab:SOTA}
    \small
    \begin{tabular}{l|cccc|ccccc}
    \toprule
    \multirow{2}{*}{Methods} & \multicolumn{4}{c|}{\textbf{SoundSpaces}} & \multicolumn{5}{c}{\textbf{RAF}}
    \\
    & GT & T60 $\downarrow$ & C50 $\downarrow$ & EDT $\downarrow$ & GT & T60 $\downarrow$ & C50 $\downarrow$ & EDT $\downarrow$ & STFT error $\downarrow$
    \\
    \midrule
    Opus-nearest  &    & 10.10 & 3.58 & 0.115 &    & 10.03 & 0.76 & 0.021 & 0.49 \\
    Opus-linear   &    &  8.64 & 3.13 & 0.097 &    & 10.19 & 0.86 & 0.029 & 0.92 \\
    AAC-nearest   &    &  9.35 & 1.67 & 0.059 &    & 22.83 & 1.97 & 0.064 & 1.04 \\
    AAC-linear    &    &  7.88 & 1.68 & 0.057 &    & 25.64 & 2.49 & 0.085 & 1.26  \\
    \midrule
    INRAS         & \checkmark &  3.14 & 0.60 & 0.019 & \checkmark &  8.01 & 0.79 & 0.025 & \textbf{0.36} \\
    NACF          & \checkmark &  2.36 & 0.50 & \textbf{0.014} & \checkmark &  \textbf{6.62} & \textbf{0.59} & \textbf{0.017} & 0.39 \\
    NACF w/ T     & \checkmark &  \textbf{2.17} & \textbf{0.49} & \textbf{0.014} & \checkmark &  7.31 & \textbf{0.59} & 0.018 & 0.39 \\
    \midrule
    NAF           &    &  3.18 & 1.06 & 0.031 &    & 10.08 & 0.71 & 0.021 & 0.64 \\
    AV-NeRF       &    &  2.47 & 0.57 & 0.016 &    &  8.11 & 0.73 & 0.021 & 0.39 \\
    NeRAF         &    &  2.14 & 0.38 & 0.010 &    &  7.47 & 0.61 & 0.020 & 0.17 \\
    \rowcolor{customgray}
    \textbf{WavNAF}      &    & \textbf{1.95} & \textbf{0.33} & \textbf{0.009} &    & \textbf{7.22} & \textbf{0.59} & \textbf{0.018} & \textbf{0.16} \\
    \bottomrule
    \end{tabular}
    \vspace{-10pt}
\end{table}

\subsubsection{Evaluation Metric}
\vspace{-5pt}
We evaluate each method using three standard acoustic metrics: \textbf{reverberation time~(T60)} for late reverberation, \textbf{clarity~(C50)} for acoustic clarity, and \textbf{early decay time~(EDT)} for initial energy decay.
We report errors with respect to ground-truth descriptors rather than raw descriptor values: T60 is reported as mean absolute percentage error~(\%), while C50 and EDT are reported as mean absolute errors in dB and seconds, respectively, averaged over test RIRs and channels.
On RAF, we additionally report the \textbf{STFT error}~\citep{baseline_naf, stfterror}, computed as the mean absolute error between predicted and ground-truth log-magnitude STFTs.
Lower is better for all metrics.
\vspace{-5pt}

\subsection{Implementation Details}
\label{sec:implementation_detail}
\vspace{-5pt}
All FDTD computations are optimized with CUDA kernels for GPU acceleration, ensuring efficient memory usage and parallel execution. We use Nerfacto~\citep{nerfacto} as our NeRF backbone and adopt ResNet50~\citep{resnet} as the feature extractor for pressure map features~(architecture details in Appendix~\ref{sec:architecture_detail}). The spatial resolution for acoustic parameter grids is set to $128\times128$. We set the step interval $m=1$, corresponding to the maximum permissible time step under the CFL condition $\Delta t_\text{CFL}$ detailed in Section~\ref{sec:background}. The source amplitude $A_\text{0}$ is initialized to 1.0 and exponentially attenuated according to the source–microphone height difference. (details in Appendix~\ref{sec:initial_amplitude}). To minimize unnecessary reflections at simulation boundaries\textemdash outside of the room\textemdash we apply a sponge layer~\citep{spongelayer} characterized by a minimum damping coefficient $\gamma_\text{min}=0.9$ (details in Appendix~\ref{sec:simulation_detail}) and additionally employ a global damping coefficient $\gamma_\text{g}=0.99$ to simulate air attenuation effect. We set batch size $B=1024$ STFT bins. Additional hyperparameters are provided in Appendix~\ref{sec:hyperparameter_detail}.

\subsection{Results}
\vspace{-5pt}
We compare WavNAF with traditional audio encoding methods~(AAC~\citep{aac}, Opus~\citep{opus}) and advanced neural acoustic synthesis models~\citep{baseline_naf, baseline_inras, baseline_avnerf, nacf, baseline_neraf}, grouping the latter according to whether they use ground-truth~(GT) mesh information.

\noindent\textbf{SoundSpaces} WavNAF consistently outperforms all baselines across evaluation metrics, demonstrating superior acoustic realism~(per-scene results in Appendix~\ref{sec:per scene results}). Notably, WavNAF achieves competitive or superior performance compared to methods that rely on ground-truth mesh information~(INRAS, NACF), despite using only visual observations without explicit geometric annotations.

\begin{table}[t]
\centering
\small
\setlength{\tabcolsep}{4pt}
\caption{Few-shot performance on RAF, averaged over Furnished and Empty Room scenes.}
\begin{tabular}{ccccc|cccc}
\toprule
\multirow{2}{*}{Training Fraction (\%)} & \multicolumn{4}{c}{NeRAF} & \multicolumn{4}{c}{WavNAF} \\
& T60 $\downarrow$ & C50 $\downarrow$ & EDT $\downarrow$ & STFT error $\downarrow$ & T60 $\downarrow$ & C50 $\downarrow$ & EDT $\downarrow$ & STFT error $\downarrow$\\
\midrule
1  & 29.2295 & 3.1740  & 0.0919 & 0.2457  & 26.5940 & 2.7225 & 0.0811  & 0.2580 \\
25 & 9.8157  & 0.8696 & 0.0266  & 0.1694 & 9.5127  & 0.7511 & 0.0236  & 0.1727  \\
50 & 8.5270  & 0.7226 & 0.0241  & 0.1737 & 8.3505  & 0.6607 & 0.0206  & 0.1726  \\
75 & 8.0687  & 0.6540 & 0.0210  & 0.1702 & 7.7141  & 0.6201 & 0.0192  & 0.1667  \\
\bottomrule
\end{tabular}
\label{tab:few_shot_RAF}
\vspace{-0.2cm}
\end{table}

\begin{table}[th]
    \vspace{-0.2cm}
    \centering
    \begin{minipage}[t!]{0.4\linewidth}%
    \setlength{\tabcolsep}{1.9pt}
    \renewcommand{\arraystretch}{1.}
        \caption{\textbf{Feature conditioning ablation study} on SoundSpaces apartment 1.}
    \label{tab:feature_conditioning}
    \centering
    {\footnotesize
    \begin{tabular}{lccc}
    \toprule
    Methods                      & T60 $\downarrow$ & C50 $\downarrow$ & EDT $\downarrow$ \\
    \midrule
    no condition                 & 2.776 & 0.590 & 0.0151                  \\
    3D grid feature              & 2.725 & 0.574 & 0.0149                 \\ \hline
    only wave feature            & 2.406 & 0.467 & 0.0122                 \\
    \rowcolor{customgray}\textbf{+ acoustic scale module} & \textbf{2.306} & \textbf{0.446} & \textbf{0.0119}                 \\
    \bottomrule
    \end{tabular}
    }
    \end{minipage} \hfill%
    \begin{minipage}[t!]{0.265\linewidth}
    \setlength{\tabcolsep}{4pt}
    \renewcommand{\arraystretch}{1.02}
        \caption{\textbf{Ablation study on $z$-axis max pooling.}}
    \label{tab:zpooling}
    \centering
    {\footnotesize
    \begin{tabular}{lccc}
    \toprule
    \(\Delta k_z\)                      & T60 $\downarrow$ & C50 $\downarrow$ & EDT $\downarrow$ \\
    \midrule
    0                 & 2.352 & 0.470 & 0.0124                  \\
    1              & 2.450 & 0.463 & 0.0121                 \\
    \rowcolor{customgray}
    2 & \textbf{2.306} & \textbf{0.446} & \textbf{0.0119}                 \\
    3 & 2.387 & 0.457 & 0.0121                 \\
    \bottomrule
    \end{tabular}
    }\end{minipage} \hfill%
    \begin{minipage}[t!]{0.3\linewidth}
    \setlength{\tabcolsep}{3pt}
    \renewcommand{\arraystretch}{1.02}
    \caption{\textbf{Ablation study on $c_{\text{min}}/c_{\text{max}}$ ratio.}}
    \label{tab:cmin_cmax_ablation}
    \centering
    {\footnotesize
    \begin{tabular}{cccc}
    \toprule
    $c_{\text{min}}/c_{\text{max}}$ & T60 $\downarrow$ & C50 $\downarrow$ & EDT $\downarrow$ \\
    \midrule
    0.6 & 2.278 & 0.459 & 0.0123 \\
    0.7 & \textbf{2.261} & 0.467 & 0.0120 \\
    0.8 & 2.377 & 0.448 & \textbf{0.0119} \\
    \rowcolor{customgray}
    0.9 & 2.306 & \textbf{0.446} & \textbf{0.0119} \\
    \bottomrule
    \end{tabular}
    }\end{minipage}%
    \vspace{-0.5cm}
\end{table}

\noindent\textbf{RAF} WavNAF improves T60, EDT, and STFT error compared to neural methods without GT mesh data. These results confirm that WavNAF effectively leverages physically-informed wave propagation priors for acoustic synthesis.

\noindent\textbf{Few-shot learning.}
Table~\ref{tab:few_shot_RAF} shows that WavNAF improves data efficiency under reduced supervision, consistently outperforming NeRAF on T60, C50, and EDT at the same training fraction.
Notably, with 50\% of RAF data, WavNAF achieves a lower EDT than NeRAF trained with 75\% of the data~(0.0206 vs. 0.0210).
These results support our hypothesis that pressure-map features act as structured inductive biases that complement learned neural acoustic representations, particularly in low-data regimes.
\vspace{-5pt}

\subsection{Ablation Study}
\label{sec:ablation_study}

\noindent\textbf{Effect of Wave Feature}
We examine the contributions of pressure-map features as wave propagation priors and the neural acoustic scaling module~(Table~\ref{tab:feature_conditioning}).
The \textit{No condition} baseline uses only positional, directional, and temporal query information, while \textit{3D grid feature} uses the static scene representation introduced in NeRAF~\citep{baseline_neraf}.
The wave feature conditioning improves RIR quality across all evaluation metrics, and the neural acoustic scaling module provides further gains through time-conditioned feature recalibration.
Figure~\ref{fig:vis_loudness_and_feature} complements this ablation with qualitative visualizations of the predicted loudness and learned representations.
WavNAF captures the broad spatial loudness pattern of the nearest-receiver ground truth (a), and the recalibrated wave features exhibit spatially organized variation (b).
In the projected features of the last hidden layer (c), wave conditioning reveals diffraction-like spatial patterns that qualitatively resemble those in the ground-truth loudness map (a), whereas static 3D grid conditioning shows clear horizontal and vertical stripe patterns.

\noindent\textbf{Effect of $z$-axis Max Pooling} We investigate the influence of the vertical max pooling size $\Delta k_z$~(Table~\ref{tab:zpooling}). A setting $\Delta k_z=0$ corresponds to using a single slice at the exact query height without any pooling. The results clearly demonstrate that employing an appropriate pooling size along the $z$-axis significantly enhances RIR quality, highlighting the benefit of aggregating the alpha grid along the vertical axis to better capture acoustic interactions and reduce surface-level noise.

\noindent\textbf{Effect of Acoustic Parameters} We investigate the impact of varying the acoustic speed ratio $c_\text{min}/c_\text{max}$ in our density-to-acoustic parameter mapping~(Equation~\ref{eq:acoustic_grid}). Table~\ref{tab:cmin_cmax_ablation} tests ratios from 0.6 to 0.9, where lower values create stronger acoustic contrasts between air and solid boundaries. Despite these variations representing different degrees of approximation, all settings consistently outperform the baseline. The results demonstrate that FDTD's physics-governed update process provides sufficient neural guidance for acoustic field learning, regardless of exact parameter values.

\begin{figure*}[t!]
    \centering
    \vspace{-0.3cm}
    \includegraphics[width=0.99\textwidth]{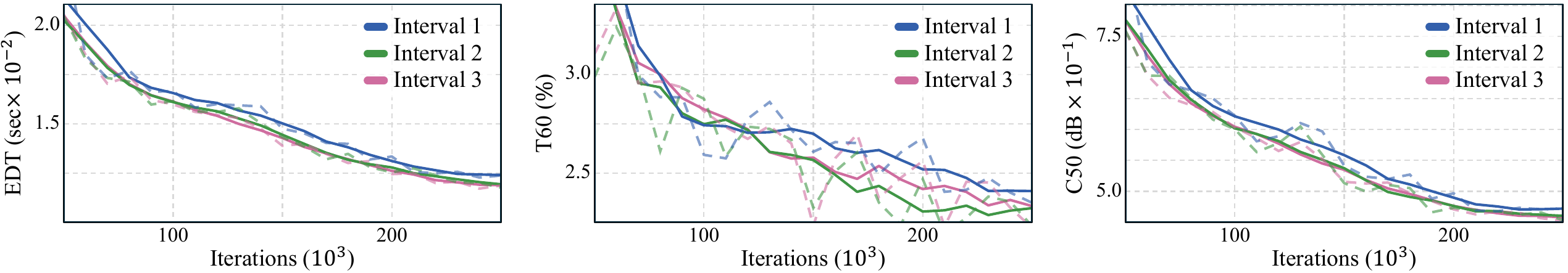}
    \vspace{-0.1cm}
    \caption{Comparison of metrics over iterations for different simulation lengths. This demonstrates that our method achieves robust results efficiently, even with temporally compressed simulations.}
    \vspace{-0.5cm}
    \label{fig:step_interval}
\end{figure*}

\noindent\textbf{Simulation Length} We examine how varying the simulation length through different step intervals affects performance. A step interval of $m$ implies selecting every $m$-th pressure map, resulting in an effective temporal resolution of $m \cdot \Delta t_\text{CFL}$. A larger step interval increases the effective FDTD rollout horizon while keeping the number of stored pressure maps fixed. In Apartment 1, m=25 would roughly match the target STFT horizon, but is computationally expensive. We therefore evaluate short rollouts up to m=3. Figure ~\ref{fig:step_interval} shows that performance is stable across these short rollouts, suggesting that early compressed probes already provide useful wave-structured conditioning.

\vspace{-5pt}

\vspace{-5pt}
\section{Discussion}
\vspace{-5pt}
\noindent\textbf{Limitation}
Despite the improvements from wave-propagation priors, several limitations remain.
First, WavNAF currently uses 2D FDTD probes for computational efficiency, which cannot fully capture vertical propagation, floor/ceiling reflections, or height-dependent scattering.
Extending the framework to efficient 3D or multi-plane wave probing is an important future direction.
Second, our visual-to-acoustic mapping uses approximate, frequency-independent parameters derived from NeRF density, rather than explicit material absorption or scattering properties.
Future work could incorporate material-aware or frequency-dependent acoustic parameterization to generate richer wave signatures while preserving the tractability of scaled probing.

\noindent\textbf{Conclusion}
In this paper, we presented WavNAF, a neural acoustic synthesis framework that augments neural acoustic fields with wave-propagation priors from FDTD simulations. Rather than using the simulated pressure maps as physically exact full-scale RIR estimates, WavNAF treats them as compressed-domain acoustic signatures that encode source-dependent propagation patterns beyond static scene geometry. By deriving approximate acoustic parameter grids from NeRF-based visual geometry, WavNAF enables scaled wave probing of the scene and provides the acoustic field with structured cues such as boundary interactions, diffraction-like spreading, and multi-order propagation effects. Our neural acoustic scaling module further recalibrates these temporally compressed wave features for full-scale RIR prediction, reducing the need for direct long-horizon FDTD simulation. Experiments and ablations show that the resulting wave features provide more effective conditioning than static geometry features and lead to consistent improvements over prior neural acoustic field baselines.

\vspace{-5pt}

\section*{Acknowledgements}
\vspace{-10pt}
This work was supported in part by MSIT/IITP (No. RS-2022-II220680, RS-2020-II201821, RS-2019-II190421, RS-2024-00459618, RS-2024-00360227, RS-2025-25442569, RS-2025-02219317), MSIT/NIPA (No. RS-2026-25621569), MSIT/NRF (No. RS-2024-00357729), and KNPA/KIPoT (No. RS-2025-25393280).
\clearpage
\bibliographystyle{abbrvnat}
\bibliography{icml2026_conference}

\clearpage
\appendix
\section{Task Definition and Dataset Details}
\subsection{Task Definition}
The task of WavNAF is to synthesize a high-fidelity Room Impulse Response (RIR) from a 3D scene represented by multi-view images. Given the visual information and arbitrary positional queries for a sound source and receiver, the model is trained to predict the corresponding RIR waveform that captures complex acoustic phenomena.

\subsection{Required Inputs}
The WavNAF model requires the following inputs to generate an RIR:
\begin{itemize}
    \item \textbf{Multi-view RGB images with known camera poses:} A set of images capturing the 3D scene from various viewpoints, used for visual reconstruction via Neural Radiance Fields (NeRF).
    \item \textbf{Query source position $(x_\text{src}, y_\text{src}, z_\text{src})$:} The 3D coordinates of the sound source.
    \item \textbf{Query receiver position $(x_\text{mic}, y_\text{mic}, z_\text{mic})$:} The 3D coordinates of the receiver.
    \item \textbf{Query directions (Dataset-specific):} Directional information for the source or receiver, which varies by dataset. Specifically, source direction $d_\text{src}$ is used for the RAF dataset, and receiver direction $d_\text{mic}$ is used for the SoundSpaces dataset.
\end{itemize}
\subsection{Output}
\label{sec:dataset dependent information}
The model's final output is a time-domain waveform of the Room Impulse Response (RIR). Internally, the model first predicts the log-magnitude Short-Time Fourier Transform (STFT) of the RIR, which is then converted to a waveform using the Griffin-Lim algorithm~\citep{griffin_lim_1, griffin_lim_2}. The output format is dataset-specific:
\begin{itemize}
    \item \textbf{SoundSpaces:} Predicts binaural (stereo) RIR with receiver directional information ($d_\text{mic})$ for discrete head orientations (0$^\circ$, 90$^\circ$, 180$^\circ$, 270$^\circ$).

    \item \textbf{RAF:}  Predicts monaural RIRs with source directional information ($d_\text{src}$).
\end{itemize}
\subsection{Datasets}
\subsubsection{SoundSpaces}
\paragraph{Audio Data}
Following previous works~\citep{baseline_inras, baseline_avnerf, nacf, baseline_neraf}, we use 90\% of the audio data for training and 10\% for testing. The Room Impulse Responses (RIRs) provided by SoundSpaces are binaural and resampled from the original 44.1 kHz to 22.05 kHz. For Short-Time Fourier Transform (STFT), we employ 512 FFT bins, with a Hann window of 512 samples and a hop length of 128 samples. All sources and microphones lie at the same height. The source is omnidirectional.
\paragraph{Visual Data} SoundSpaces provides visual data captured via Habitat Sim~\citep{habitat_sim} with RGB images of resolution $512 \times 512$ and a field of view of 90 degrees. Images for training were sampled at varying numbers depending on the size of the environment: 45 images for small rooms, 75 images for medium rooms, and 150 images for large rooms. Each training image is captured from positions randomly selected at the edges of the room, oriented towards the center with random offsets. Additionally, 50 randomly sampled test poses are used to evaluate visual performance.
\subsubsection{RAF}
\label{sec:raf_dataset}
\paragraph{Audio Data}
Following previous works~\citep{dataset_raf, baseline_neraf}, we use 80\% of the audio data for training and the remaining 20\% for testing. Audio clips are clipped to 0.32 seconds and sampled at 48 kHz. For STFT, we employ 1024 FFT bins, a Hann window of size 512, and a hop length of 256. The source and microphone can be located at different heights. The microphone is omnidirectional, and the source is directional.
\paragraph{Visual Data}
Visual data in RAF are multi-view images captured using the VR-NeRF~\citep{vr_nerf} camera rig Eyeful Tower. From the available 22 camera views, we select images from cameras 20 to 25 to ensure adequate overlap. Images have a resolution of $684\times1024$ pixels. To limit the amount of visual training data, one-third of these images are randomly subsampled, with 90\% of the selected images used for training and 10\% reserved for evaluation.
\begin{figure*}[htp!]
  \centering
  \includegraphics[
    width=\textwidth,
    clip
  ]{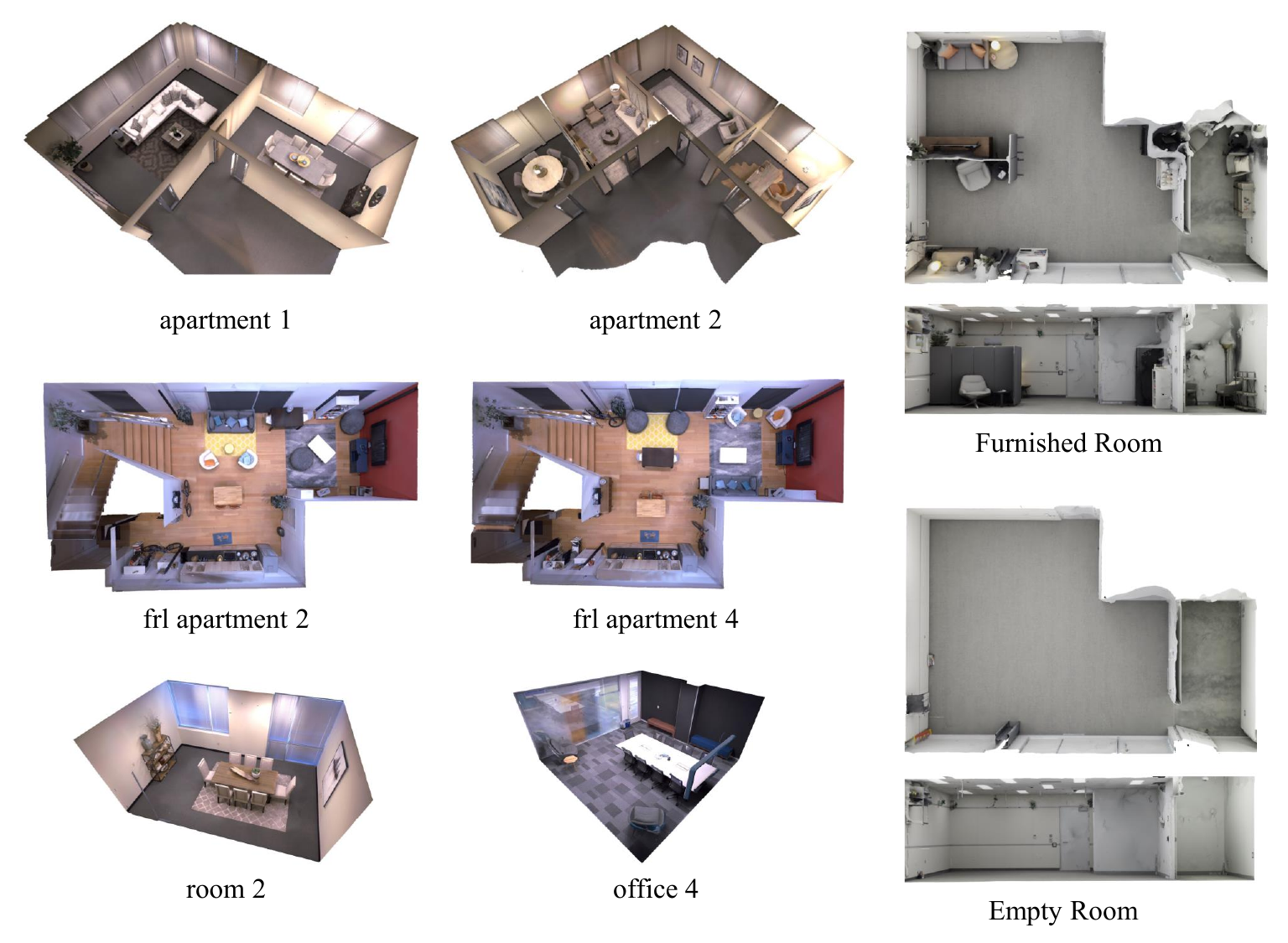}
  \caption{Overview of the used datasets. Our benchmarks span both synthetic and real-world domains, covering diverse room scales and layouts.}
  \vspace{-20pt}
  \label{fig:dataset_visualization}
\end{figure*}

\section{Additional Method Details}
\subsection{Architecture Detail}
\label{sec:architecture_detail}
\subsubsection{Neural Acoustic Scaling Module}
The Acoustic Scaling Layer adjusts simulation-derived features to account for temporal scaling variations. It consists of two separate MLP branches, $\mu$ and $\nu$, each comprising two fully-connected layers with a hidden dimension of 128 and ReLU activation functions. Both branches receive the normalized time query as input.
\subsubsection{Feature Fusion MLP}
The Feature Fusion MLP architecture used in our model closely follows the design described in NeRAF~\citep{baseline_neraf}. Specifically, the network consists of two MLP blocks. The first MLP block takes as input a concatenation of encoded positional information, directional embeddings, and encoded wave features obtained via a ResNet. This block comprises 5 fully-connected layers, each followed by Leaky ReLU activations with a slope 0.1, resulting in an intermediate 512-dimensional representation. The second MLP block processes this intermediate representation to predict the STFT bins corresponding to time queries, featuring separate output heads per audio channel. The final layer utilizes a scaled tanh activation function to appropriately map the output to the log-magnitude STFT range.

\subsection{Implementation Detail}
\subsubsection{Hyperparameters}
\label{sec:hyperparameter_detail}
We utilize the Adam optimizer with $\beta_1 = 0.9$, $\beta_2 = 0.999$, and $\epsilon = 10^{-15}$. The initial learning rate is set to $10^{-4}$ and exponentially decreases to $10^{-8}$. For the first 2,000 iterations, only the NeRF component is trained to allow adequate initialization. The training batch sizes are 4,096 rays for NeRF and 1,024 STFT bins for the audio model. The total training duration is 500,000 iterations, selecting the best-performing model across these iterations. These hyperparameters remain consistent across both SoundSpaces and RAF datasets.
\subsubsection{Learning Objective Detail}
We set $\lambda_\text{A}=10^{-3}$, $\lambda_\text{SC}=10^{-1}$, and empirically set $\lambda_\text{SL}$ to 1 for SoundSpaces and 3 for RAF.

\subsection{FDTD Wave Simulation Detail}
\label{sec:simulation_detail}
\subsubsection{Sponge Layer Detail.} We implement a sponge layer $\gamma_\text{s}$ to mitigate boundary reflections during simulation. This sponge layer has a thickness of 8 grid points, where damping coefficients gradually increase from $\gamma_\text{min} = 0.9$ at the outer boundary to 1.0 towards the interior, following a quadratic profile.
\subsubsection{Initial Amplitude Setting.}
\label{sec:initial_amplitude}
The initial amplitude $A_\text{0}$ for each batch is adjusted based on the vertical distance between the source and microphone positions. This adjustment accounts for the natural attenuation of sound energy with increasing vertical distance. Specifically, the amplitude $A_\text{0}$ is scaled exponentially by $\exp(-\alpha \cdot |z_\text{src}-z_\text{mic}|)$, where $\alpha$ is set to 0.01.

\subsection{First-Order System Formulation for FDTD}
\label{appendix:fdtd_derivation}

The FDTD scheme presented in Equations (\ref{eq:wave_equation})-(\ref{eq:pressure_update}) originates from the physically-motivated first-order system of the wave equation rather than direct discretization of the second-order form. We provide the complete mathematical derivation connecting the continuous wave equation to our discrete FDTD formulation.

\subsubsection{From Second-Order to First-Order System}

Starting from the acoustic wave equation in Equation (\ref{eq:wave_equation}), we reformulate it as a first-order system based on fundamental conservation laws:

\textbf{Conservation of momentum} (linearized Euler equation):
\begin{equation}
    \rho_0 \frac{\partial \mathbf{v}}{\partial t} + \nabla p = 0 \quad \Rightarrow \quad \frac{\partial \mathbf{v}}{\partial t} = -\frac{1}{\rho}\nabla p
\end{equation}

\textbf{Conservation of mass} with equation of state:
\begin{equation}
    \frac{\partial p}{\partial t} = -\rho c^2 \nabla \cdot \mathbf{v}
\end{equation}

where $\mathbf{v}$ is the particle velocity vector, $p$ is acoustic pressure, $\rho$ is the medium density, and $c$ is the speed of sound.

\subsubsection{Finite-Difference Discretization}

We discretize this first-order system using staggered grids with spatial steps $\Delta x, \Delta y$ and time step $\Delta t$:

\textbf{Step 1 - Pressure Gradient Computation:}
\begin{equation}
    \left.\frac{\partial p}{\partial x}\right|_{i+1/2,j} \approx \frac{p_{i+1,j} - p_{i,j}}{\Delta x}, \quad
    \left.\frac{\partial p}{\partial y}\right|_{i,j+1/2} \approx \frac{p_{i,j+1} - p_{i,j}}{\Delta y}
\end{equation}

\textbf{Step 2 - Velocity Update:}
\begin{equation}
    v_x^{n+1} = v_x^n - \frac{\Delta t}{\rho_{i,j}}\frac{\partial p}{\partial x}, \quad
    v_y^{n+1} = v_y^n - \frac{\Delta t}{\rho_{i,j}}\frac{\partial p}{\partial y}
\end{equation}

\textbf{Step 3 - Velocity Divergence:}
\begin{equation}
    \nabla \cdot \mathbf{v}|_{i,j} \approx \frac{v_{x,i,j} - v_{x,i-1,j}}{\Delta x} + \frac{v_{y,i,j} - v_{y,i,j-1}}{\Delta y}
\end{equation}

\textbf{Step 4 - Pressure Update:}
\begin{equation}
    p^{n+1} = p^n - \rho_{i,j}c_{i,j}^2\Delta t(\nabla \cdot \mathbf{v})
\end{equation}

The spatially-varying parameters $c_{i,j}$ and $\rho_{i,j}$ arise naturally from discretizing the continuous parameters $c(\mathbf{X})$ and $\rho(\mathbf{X})$ onto the computational grid, enabling heterogeneous media modeling. This first-order system is mathematically equivalent to the original second-order wave equation but provides a computationally stable framework for time-stepping with proper boundary condition handling.

\section{Downsampled RIR Training}
\label{sec:downsampled_protocol}
All RAF results in the main paper follow the original protocol of NeRAF~\citep{baseline_neraf}, which uses the full-band 48\,kHz RIRs, the 80/20 train/test split, and the NeRAF evaluation implementation (Appendix~\ref{sec:raf_dataset}). In contrast, recent geometry- and physics-aware methods evaluated on RAF, namely AVR~\citep{avr} and AV-DAR~\citep{avdar}, train and evaluate on RIRs downsampled to 16\,kHz, use their own train/test split, and compute acoustic metrics with different definitions. Their published numbers are therefore not directly comparable to Table~\ref{tab:SOTA}. We retrain WavNAF under the official AV-DAR protocol: we use AV-DAR's 16\,kHz preprocessing, its released train/test split, and its original evaluation code. All results in this section follow this protocol and are separate from the 48\,kHz results reported in the main paper.

Under the 16\,kHz protocol, each RIR is clipped to 0.32\,s (5,120 samples). WavNAF predicts the log-magnitude STFT with 512 FFT bins, a Hann window of 256 samples, and a hop length of 128 samples, resulting in 40 STFT frames per RIR. Unless noted otherwise, the architecture follows the 48\,kHz setting (Appendix~\ref{sec:architecture_detail}).

\subsection{Evaluation Metrics}
\label{sec:avdar_metrics}
We use the four metrics of the AV-DAR evaluation code: Loudness, C50, EDT, and T60 errors. All metrics are computed per test RIR between the predicted RIR $\hat{h}$ and the ground-truth RIR $h$ sampled at $f_s=16$\,kHz, and then averaged over the test set. Lower is better for all metrics. Let $E(t)=\sum_{\tau \geq t} h^2(\tau)$ denote the Schroeder backward-integrated energy decay curve of $h$, and let $L(t)=10\log_{10}\bigl(E(t)/E(0)\bigr)$ denote its level in dB.
\begin{itemize}
    \item \textbf{Loudness error (dB).} The loudness of an RIR is its total energy in dB, $\mathcal{L}(h)=10\log_{10}\bigl(\frac{1}{f_s}\sum_{t} h^2(t)\bigr)$, and the error is $|\mathcal{L}(\hat{h})-\mathcal{L}(h)|$. This metric measures whether the overall energy, \textit{i.e.}, the attenuation between the source and the receiver, is correctly predicted.
    \item \textbf{C50 error (dB).} Clarity is the early-to-late energy ratio with a 50\,ms boundary, $\mathrm{C50}(h)=10\log_{10}\bigl(\frac{E(0)-E(t_{50})}{E(t_{50})}\bigr)$, where $t_{50}$ is the sample index corresponding to 50\,ms. The error is $|\mathrm{C50}(\hat{h})-\mathrm{C50}(h)|$.
    \item \textbf{EDT error (s).} The early decay time is the time for $L(t)$ to decay from 0\,dB to $-10$\,dB, extrapolated to a 60\,dB decay (\textit{i.e.}, multiplied by 6). The error is $|\mathrm{EDT}(\hat{h})-\mathrm{EDT}(h)|$.
    \item \textbf{T60 error (relative).} The reverberation time is measured from the interval in which $L(t)$ decays from $-5$\,dB to $-25$\,dB, extrapolated to a 60\,dB decay (\textit{i.e.}, multiplied by 3). The error is the relative error $|\mathrm{T60}(\hat{h})-\mathrm{T60}(h)|/\mathrm{T60}(h)$, reported as a fraction rather than a percentage.
\end{itemize}
\paragraph{Differences from the 48\,kHz protocol.}
The main difference lies in T60. The NeRAF evaluation used in the main paper applies a 200\,Hz high-pass filter to the RIR, estimates T60 from the $-5$\,dB to $-15$\,dB decay range, and reports the relative error as a percentage, whereas the AV-DAR evaluation uses the unfiltered RIR, the $-5$\,dB to $-25$\,dB decay range, and reports the relative error as a fraction. Hence, a T60 error of 0.0398 in this section corresponds to 3.98\% but is not numerically comparable to the T60 errors in the main paper. C50 and EDT measure the same acoustic descriptors in both protocols, but their implementations differ in numerical thresholding and, for EDT, the treatment of the decay onset. The STFT error used in the main paper is not part of the AV-DAR evaluation and is replaced by the Loudness error.

\subsection{Comparison with AVR and AV-DAR}
\label{sec:avdar_comparison}
Table~\ref{tab:avdar_full} compares WavNAF with AVR~\citep{avr} and AV-DAR~\citep{avdar} on the two RAF scenes using 100\% of the official AV-DAR training split. WavNAF outperforms AVR and both AV-DAR variants on all four metrics in both scenes. The gap is particularly large against AVR, which, like WavNAF, does not require any explicit scene geometry: WavNAF reduces the C50, EDT, and T60 errors of AVR by 41--43\%, 28--37\%, and 43--51\%, respectively, across the two rooms. The two AV-DAR variants are discussed in Appendix~\ref{sec:mesh_dependency}.

\begin{table}[h]
\vspace{-5pt}
\centering
\small
\caption{Comparison with AVR and AV-DAR on RAF under the 16\,kHz AV-DAR protocol with 100\% of the training split. All values are errors (lower is better); T60 error is relative (fraction). Checkmarks (\checkmark) in the GT column denote methods using ground-truth mesh information.}
\vspace{5pt}
\begin{tabular}{llccccc}
\toprule
Scene & Method & GT & Loudness $\downarrow$ & C50 $\downarrow$ & EDT $\downarrow$ & T60 $\downarrow$ \\
\midrule
\multirow{4}{*}{Furnished} & AVR & & 1.4568 & 0.9738 & 0.0323 & 0.0696 \\
 & AV-DAR (polished GT mesh) & \checkmark & 1.3715 & 0.5807 & 0.0209 & 0.0510 \\
 & AV-DAR (NeRF-derived mesh) & & 1.3104 & 0.6872 & 0.0239 & 0.0544 \\
 & WavNAF & & \textbf{1.1021} & \textbf{0.5780} & \textbf{0.0204} & \textbf{0.0398} \\
\midrule
\multirow{4}{*}{Empty} & AVR & & 1.4463 & 1.0105 & 0.0328 & 0.0742 \\
 & AV-DAR (polished GT mesh) & \checkmark & 1.9019 & 0.6914 & 0.0278 & 0.0634 \\
 & AV-DAR (NeRF-derived mesh) & & 1.8977 & 0.7062 & 0.0294 & 0.0621 \\
 & WavNAF & & \textbf{0.8130} & \textbf{0.5720} & \textbf{0.0237} & \textbf{0.0365} \\
\bottomrule
\end{tabular}
\label{tab:avdar_full}
\end{table}

\subsection{Wave Feature Fidelity Control}
\label{sec:wave_feature_control}
The ablation in Section~\ref{sec:ablation_study} shows that pressure-map conditioning outperforms static geometry conditioning, but it does not fully separate meaningful wave-propagation structure from the mere addition of a source-conditioned feature or extra model capacity. Note that the pressure-map encoder receives no geometry map directly; the scene geometry influences the wave feature only through the FDTD-evolved pressure field and the source/microphone indicator maps. To isolate the contribution of the physical alignment of the wave feature, we introduce two controls that perturb only the input of the FDTD simulation while keeping the network architecture, the feature dimensionality, and all other inputs unchanged:
\begin{itemize}
    \item \textbf{Wrong source.} The pressure map is generated from a deterministic incorrect source position, while the correct source and microphone positions are retained in the remaining network inputs. This preserves a structured, non-static, source-dependent feature but breaks its physical alignment with the target RIR.
    \item \textbf{Free space.} The pressure map is generated from the correct source position after replacing the acoustic parameter grid derived from the NeRF density with an empty grid. This preserves direct free-space propagation from the correct source while removing geometry-dependent reflections and other room interactions.
\end{itemize}
Both controls are trained and evaluated under the same 16\,kHz protocol on the RAF Furnished Room, and the default WavNAF in Table~\ref{tab:wave_feature_control} is the same model as in Table~\ref{tab:avdar_full}.

\begin{table}[h]
\centering
\small
\caption{Wave feature fidelity control on the RAF Furnished Room under the 16\,kHz AV-DAR protocol. Only the pressure map fed to the encoder is altered; the network architecture and all other inputs are unchanged.}
\vspace{5pt}
\begin{tabular}{lcccc}
\toprule
Pressure-map condition & Loudness $\downarrow$ & C50 $\downarrow$ & EDT $\downarrow$ & T60 $\downarrow$ \\
\midrule
Wrong source & 0.8701 & 0.6485 & 0.0231 & 0.0429 \\
Free space (correct source, empty grid) & \textbf{0.8209} & 0.6316 & 0.0225 & \textbf{0.0386} \\
Correct source and room geometry (Ours) & 1.1021 & \textbf{0.5780} & \textbf{0.0204} & 0.0398 \\
\bottomrule
\end{tabular}
\label{tab:wave_feature_control}
\end{table}

As shown in Table~\ref{tab:wave_feature_control}, both controls degrade C50 and EDT, and the wrong-source control additionally degrades T60. Thus, providing a structured, non-static pressure map is insufficient by itself: the wave feature must remain aligned with the queried source, and removing the room geometry from the simulation also reduces clarity and early-decay accuracy.
The consistent EDT degradation is particularly informative, since EDT reflects the initial energy decay of the RIR. This early region is shaped by the direct arrival and the earliest source--scene interactions, including low-order reflections and diffraction around nearby boundaries. When the pressure map is generated from an incorrect source or without the room geometry, the model loses these physically aligned early-propagation cues, which cannot be fully recovered from the remaining positional inputs.
While these controls do not isolate diffraction or interference individually, they indicate that WavNAF benefits from source-aligned and geometry-conditioned wave-propagation structure, rather than merely from additional feature dimensionality or a generic source-conditioned spatial input.

\subsection{Few-shot Learning}
\label{sec:avdar_few_shot}
We further compare WavNAF with AV-DAR in a reduced-data setting. We randomly sample 10\% of the official AV-DAR training split and use the same subset for both methods; the test split is unchanged. As in Appendix~\ref{sec:few shot}, training and evaluation are performed within the same scene, so this setting measures learning from reduced acoustic supervision in a known room rather than generalization to unseen rooms.

\begin{table}[h]
\centering
\small
\vspace{-5pt}
\caption{Few-shot learning on RAF under the 16\,kHz AV-DAR protocol with 10\% of the training split. Both methods use the same training subset.}
\vspace{5pt}
\begin{tabular}{llcccc}
\toprule
Scene & Method & Loudness $\downarrow$ & C50 $\downarrow$ & EDT $\downarrow$ & T60 $\downarrow$ \\
\midrule
\multirow{2}{*}{Furnished} & AV-DAR & 1.3562 & 0.9228 & \textbf{0.0332} & 0.0742 \\
 & WavNAF & \textbf{1.1122} & \textbf{0.9036} & 0.0336 & \textbf{0.0724} \\
\midrule
\multirow{2}{*}{Empty} & AV-DAR & 2.3317 & 1.1270 & 0.0462 & 0.0955 \\
 & WavNAF & \textbf{1.0985} & \textbf{0.8675} & \textbf{0.0379} & \textbf{0.0647} \\
\bottomrule
\end{tabular}
\label{tab:avdar_few_shot}
\end{table}

As shown in Table~\ref{tab:avdar_few_shot}, WavNAF outperforms AV-DAR in seven of the eight scene--metric comparisons. The only exception is the EDT error in the Furnished Room, where the difference is marginal (0.0336 vs.\ 0.0332). The gains are most pronounced in the Empty Room, where WavNAF reduces the Loudness, C50, EDT, and T60 errors of AV-DAR by 53\%, 23\%, 18\%, and 32\%, respectively. This is consistent with the 48\,kHz few-shot results in Appendix~\ref{sec:few shot}, indicating that the wave-propagation prior provides useful guidance under limited supervision.

\subsection{Dependency on Explicit Scene Geometry}
\label{sec:mesh_dependency}
AV-DAR, similarly to INRAS~\citep{baseline_inras} and NACF~\citep{nacf}, assumes access to the ground-truth scene geometry. Especially, AV-DAR requires a polished mesh to perform beam tracing. WavNAF, in contrast, only uses multi-view images and derives its acoustic parameter grid from the NeRF density. To assess how much AV-DAR relies on this privileged geometry, we additionally evaluate AV-DAR with a mesh extracted from the NeRF learned by the visual component of WavNAF, instead of the polished ground-truth mesh. In this way, both methods rely on the same image-derived scene representation, and the comparison isolates how each method exploits it.

As shown in Table~\ref{tab:avdar_full}, replacing the polished ground-truth mesh with the NeRF-derived mesh degrades the C50 and EDT errors of AV-DAR in both rooms (Furnished: 0.5807 $\rightarrow$ 0.6872 and 0.0209 $\rightarrow$ 0.0239; Empty: 0.6914 $\rightarrow$ 0.7062 and 0.0278 $\rightarrow$ 0.0294), and the T60 error in the Furnished Room (0.0510 $\rightarrow$ 0.0544). This indicates that the explicit beam tracing of AV-DAR is sensitive to the accuracy of the input geometry, especially for clarity and the early part of the RIR. WavNAF outperforms both AV-DAR variants on all metrics without requiring an explicit or polished mesh. We attribute this to the use of the reconstructed geometry as the medium of a short wave simulation rather than as exact reflecting surfaces: the pressure maps serve as compressed-domain source--scene interaction signatures, and the neural acoustic field together with the Neural Acoustic Scaling Module learns the residual mapping to the full-scale RIR, so that local geometric inaccuracies of the reconstruction do not directly translate into errors in the predicted reflection paths.

\section{Additional Experimental Results}
\subsection{Per-scene Results}
\label{sec:per scene results}
This section provides detailed per-scene evaluation results. Table~\ref{tab:per_scene_soundspaces} shows results for individual scenes in the SoundSpaces dataset, Table~\ref{tab:per_scene_raf} presents results for the RAF dataset.
\vspace{-15pt}
\begin{table}[h]
\centering
\small
\caption{Per-scene results on SoundSpaces dataset}
\begin{tabular}{llcccc}
\toprule
Method & scene & T60 $\downarrow$ & C50 $\downarrow$ & EDT $\downarrow$ \\
\midrule
\multirow{6}{*}{WavNAF}
& Apartment 1 & 2.306 & 0.446 & 0.0119 \\
& Apartment 2 & 2.400 & 0.478 & 0.0111 \\
& FRL Apartment 2 & 2.294 & 0.323 & 0.0105 \\
& FRL Apartment 4 & 2.717 & 0.262 & 0.0085 \\
& Room 2 & 0.928 & 0.254 & 0.0084 \\
& Office 4 & 1.056 & 0.239 & 0.0063 \\
\midrule
& Average & 1.95 & 0.33 & 0.009 \\
\bottomrule
\end{tabular}

\label{tab:per_scene_soundspaces}
\end{table}
\vspace{-20pt}
\begin{table}[h]
\centering
\small
\caption{Per-scene results on RAF dataset}
\begin{tabular}{llccccc}
\toprule
Method & scene & T60 $\downarrow$ & C50 $\downarrow$ & EDT $\downarrow$ & STFT error $\downarrow$ \\
\midrule
\multirow{2}{*}{WavNAF}
& Furnished Room & 6.850 & 0.594 & 0.0179 & 0.1693 \\
& Empty Room & 7.585 & 0.577 & 0.0180 & 0.1586 \\
\midrule
& Average & 7.22 & 0.59 & 0.018 & 0.16 \\
\bottomrule
\end{tabular}

\label{tab:per_scene_raf}
\end{table}
\vspace{-5pt}

\subsection{Computational Cost Analysis}
This section provides a detailed computational cost analysis of our method, focusing on the FDTD simulation overhead and its practical implications for training and deployment.

\subsubsection{Inference Time Breakdown}
\begin{figure*}[htp!]
  \centering
  \vspace{-0.2cm}
  \includegraphics[
    width=\textwidth,
    clip
  ]{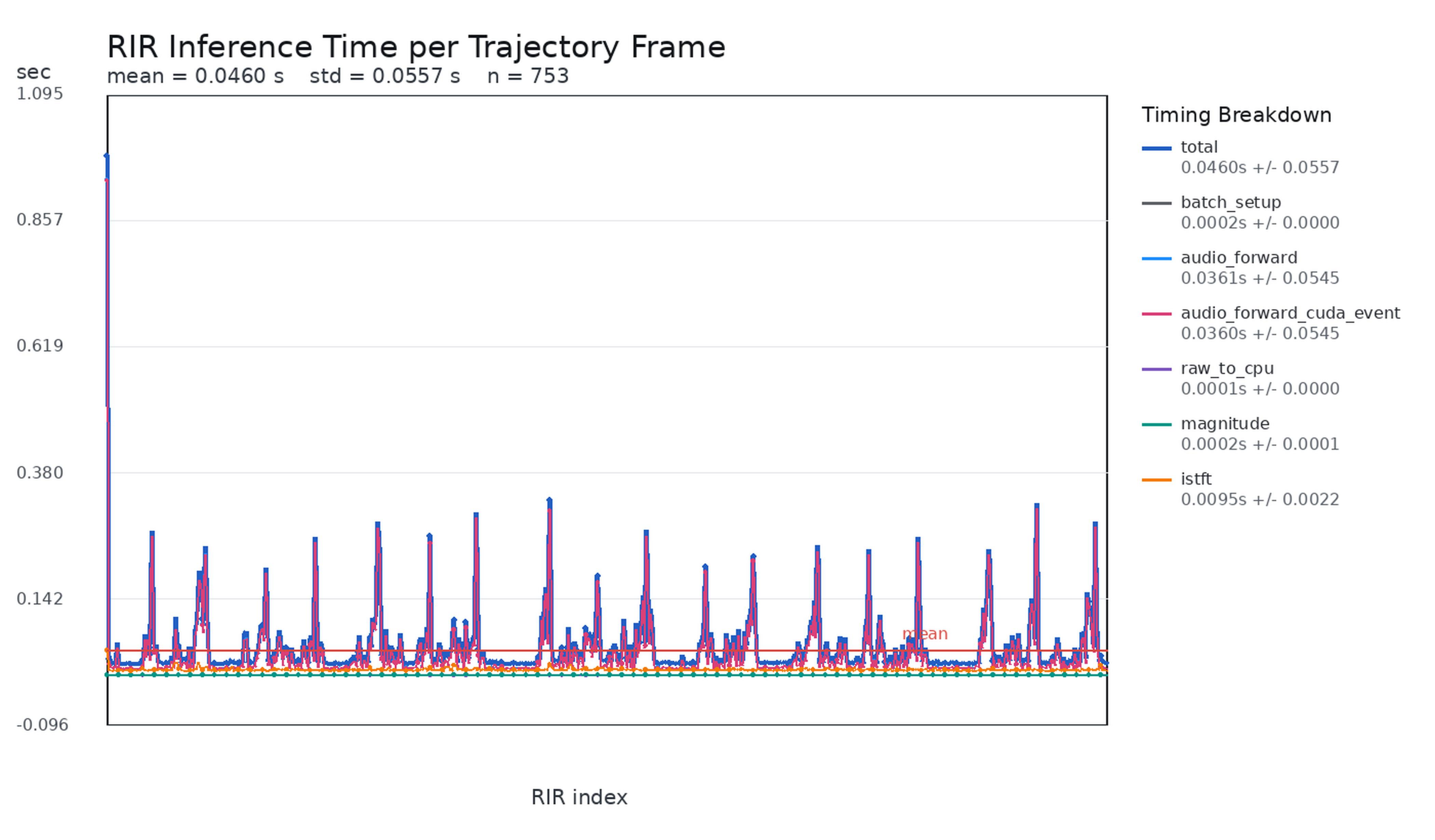}
  \vspace{-0.5cm}
  \caption{Inference cost analysis of supplementary demo at furnished room.}
  \label{fig:inference_cost}
    \vspace{-0.5cm}
\end{figure*}

\begin{figure*}[htp!]
  \centering
  \includegraphics[
    width=\textwidth,
    clip
  ]{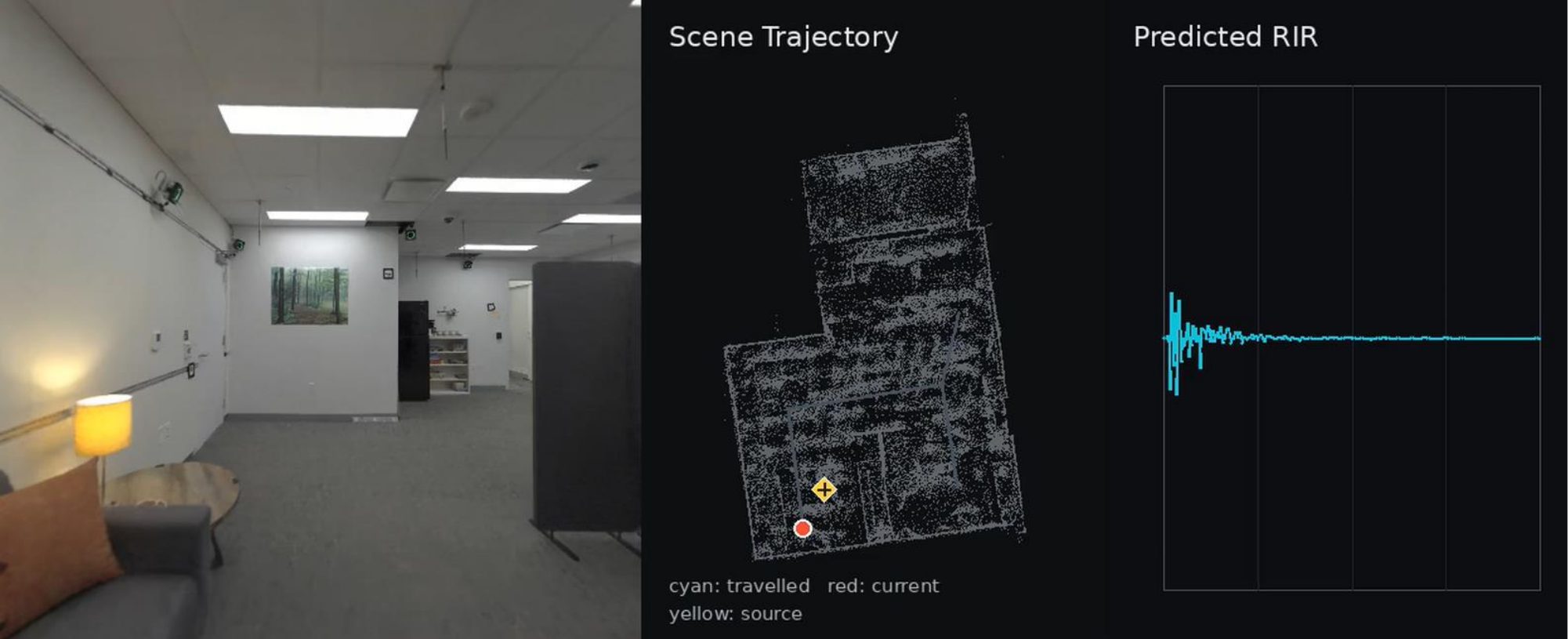}
  \caption{
  Representative frame from our RAF Furnished Room video demo. In the supplementary material, we provide demos for both Furnished Room and Empty Room scenes, each with two audio variations: a simple sound effect version and a music version. Each trajectory sample corresponds to one microphone pose and one predicted RIR.}
  \label{fig:video_demo}
  \vspace{-0.5 cm}
\end{figure*}

Figure~\ref{fig:inference_cost} reports the per-RIR inference latency measured during demo audio generation. Each
sample on the horizontal axis corresponds to one microphone pose along the trajectory, i.e., one predicted room
impulse response (RIR). The measurements were collected on a workstation with an NVIDIA RTX PRO 6000 GPU and an
Intel(R) Xeon(R) Gold 5416S CPU. The corresponding video demo is included in the supplementary material, with a representative RAF Furnished Room frame shown in Figure~\ref{fig:video_demo}.

The breakdown decomposes the end-to-end RIR prediction time into the following components. \texttt{total} denotes
the wall-clock time required to predict one RIR, from constructing the input batch to reconstructing the waveform.
\texttt{batch\_setup} measures the construction of audio batch tensors, including the source position, microphone
position, source rotation for the current trajectory sample. \texttt{audio\_forward}
measures the wall-clock time for the WavNAF audio forward pass, including neural audio inference and the CUDA wave
simulation. The \texttt{audio\_forward\_cuda\_event} reports CUDA-event timing for the same forward
section, excluding part of the Python-side overhead included in \texttt{audio\_forward}. \texttt{raw\_to\_cpu}
measures the transfer and conversion of the raw predicted STFT tensor from GPU memory to a CPU NumPy array.
\texttt{magnitude} measures conversion from the predicted log-STFT representation to a clipped linear magnitude
representation and transfer back to the selected device. Finally, \texttt{istft} measures the Griffin--Lim inverse
STFT step used to reconstruct the waveform RIR from the predicted magnitude.

\subsection{Few-shot Learning}
\label{sec:few shot}
To evaluate the data efficiency of our physics-informed approach, we conduct experiments under reduced training data using both the SoundSpaces and RAF datasets. Table~\ref{tab:few_shot} presents the SoundSpaces results, while Table~\ref{tab:few_shot_RAF} reports the performance averaged over the two RAF scenes (Furnished Room and Empty Room).

Across both datasets, our model leads to consistently improved generalization in low-data regimes. On SoundSpaces, WavNAF trained with only 50\% of the data achieves performance comparable to NeRAF trained with 75\%. A similar trend is observed on RAF: with 50\% of the data, WavNAF attains an EDT of 0.0206, slightly outperforming NeRAF even when the latter is trained with 75\% of the data (EDT = 0.0210).

These consistent improvements across datasets and room configurations indicate that our physics-informed features complement, rather than replace, learned representations. The wave-based priors provide robust guidance under limited supervision, enabling stable reconstruction of both early and higher-order reflections even in challenging few-shot settings.

\begin{table}[h]
\centering
\small
\caption{Few-shot learning performance comparison at SoundSpaces apartment 1}
\begin{tabular}{cccc|ccc}
\toprule
\multirow{2}{*}{Training Fraction (\%)} & \multicolumn{3}{c}{NeRAF} & \multicolumn{3}{c}{WavNAF} \\
& T60 $\downarrow$ & C50 $\downarrow$ & EDT $\downarrow$ & T60 $\downarrow$ & C50 $\downarrow$ & EDT $\downarrow$ \\
\midrule
25 & 5.378  & 0.853 & 0.0226 & 4.247 & 0.726  & 0.0200  \\
50 & 3.869  & 0.686 & 0.0180 & 3.074 & 0.553  & 0.0152  \\
75 & 2.954  & 0.610 & 0.0158 & 2.407 & 0.501  & 0.0137  \\
\bottomrule
\end{tabular}

\label{tab:few_shot}
\end{table}

\section{Hyperparameter Ablation Study}
\label{sec: hyperparameter ablation study}
We conduct comprehensive ablation studies to validate the robustness of our approach to various hyperparameter choices. These experiments demonstrate that our physics-informed framework provides consistent improvements regardless of specific parameter settings.

\subsection{Global Damping Coefficient}
Table~\ref{tab:damping_ablation} analyzes the effect of the global damping coefficient $\gamma_\text{g}$, which models air absorption during wave propagation. Setting $\gamma_\text{g} = 1.0$ represents no damping, while $\gamma_\text{g} = 0.99$ introduces gradual energy dissipation. While the presence of damping slightly improves performance, our method maintains substantial advantages over baselines even without damping, confirming that the structural information from wave physics mainly drives our performance gains.

\begin{table}[h]
\centering
\small
\caption{Ablation study on global damping coefficient. Results at Apartment 1 of SoundSpaces.}
\begin{tabular}{lcccc}
\toprule
Method & T60 $\downarrow$ & C50 $\downarrow$ & EDT $\downarrow$ \\
\midrule
without global damping ($\gamma_\text{global}=1.0$) & 2.416 & 0.456 & \textbf{0.0118} \\
with global damping ($\gamma_\text{global}=0.99$) & \textbf{2.306} & \textbf{0.446} & 0.0119 \\
\bottomrule
\end{tabular}

\label{tab:damping_ablation}
\end{table}

\section{Visualizations}
\subsection{Wave Simulation Visualization}
\begin{figure*}[htp!]
  \centering
  \vspace{-0.2cm}
  \includegraphics[
    width=\textwidth,
    clip
  ]{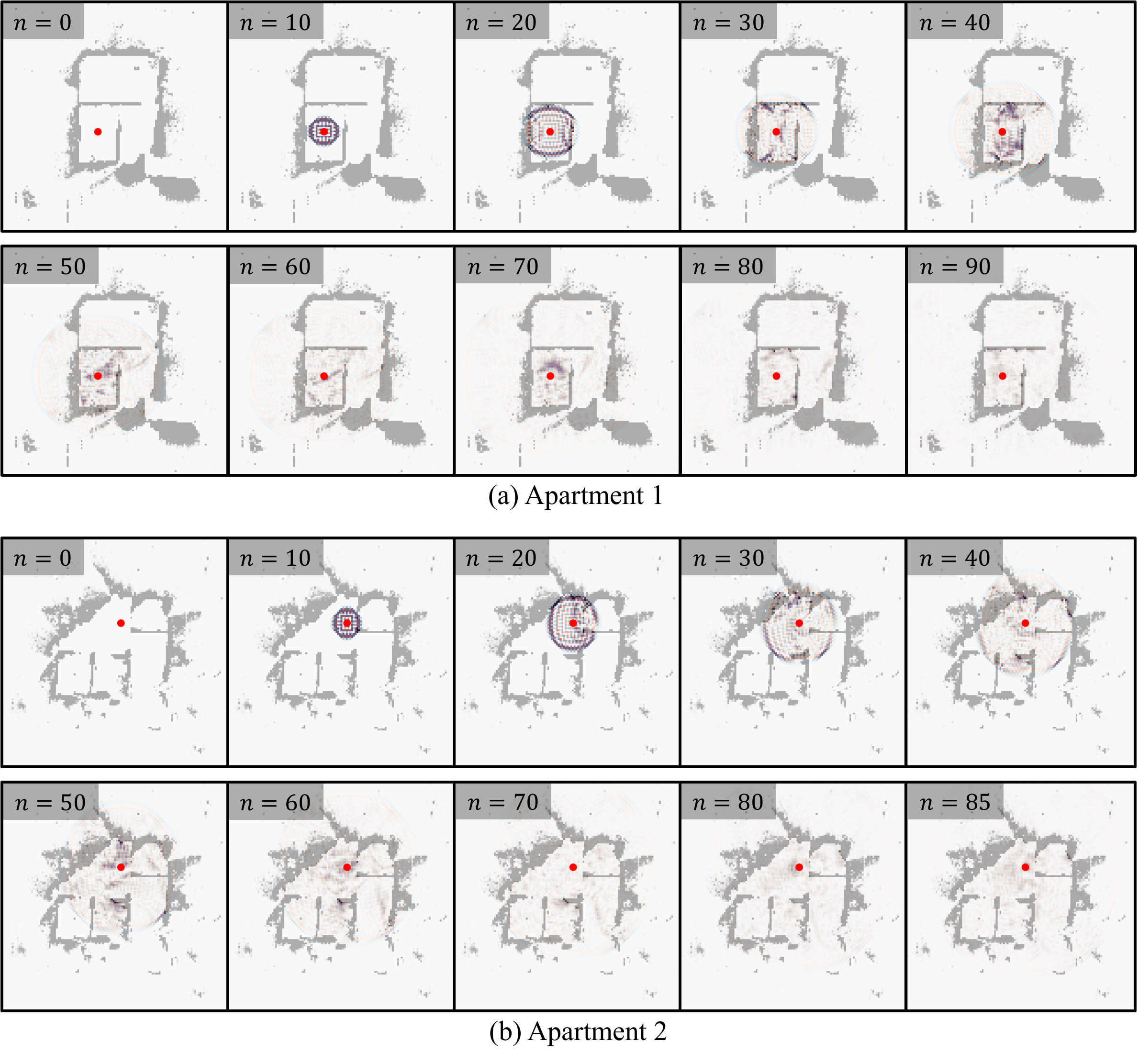}
  \vspace{-0.5cm}
  \caption{The gray regions visualize the scene geometry used to build the acoustic parameter grid, but are included only for readability. They are not fed to the wave-feature extractor, which receives only the pressure map and source/microphone indicator maps.}
  \label{fig:vislualize}
\end{figure*}

We visualize wave simulation results for scenes with complex, multi-room layouts from the SoundSpaces dataset. A subset of frames from the full simulation sequence is selected to illustrate the temporal evolution of the simulated pressure field. These visualizations qualitatively show structured wavefront propagation and boundary interactions over successive time steps, including multi-path propagation, reflections, and diffraction-like spreading around scene structures.

\subsection{Neural Acoustic Scaling Module Visualization}
\label{sec:acoustic_scale_module_vis}
We visualize the adaptive scaling behavior of our Neural Acoustic Scaling Module by plotting the scaling ratio $||\hat{f}_t||_2/||f_t||_2$, as a function of normalized time, where $f_t$ represents the original feature extracted from the pressure map and $\hat{f_t}=\mu_t \odot f_t + \nu_t$ represents the scaled feature.

This visualization shows that the module applies time-dependent feature recalibration to compressed wave signatures. Rather than directly aligning FDTD timesteps with RIR samples, the module learns how much the wave-derived conditioning should be adjusted across the predicted RIR timeline.
\begin{figure*}[htp!]
  \centering
  \vspace{-0.2cm}
  \includegraphics[
    width=\textwidth,
    clip
  ]{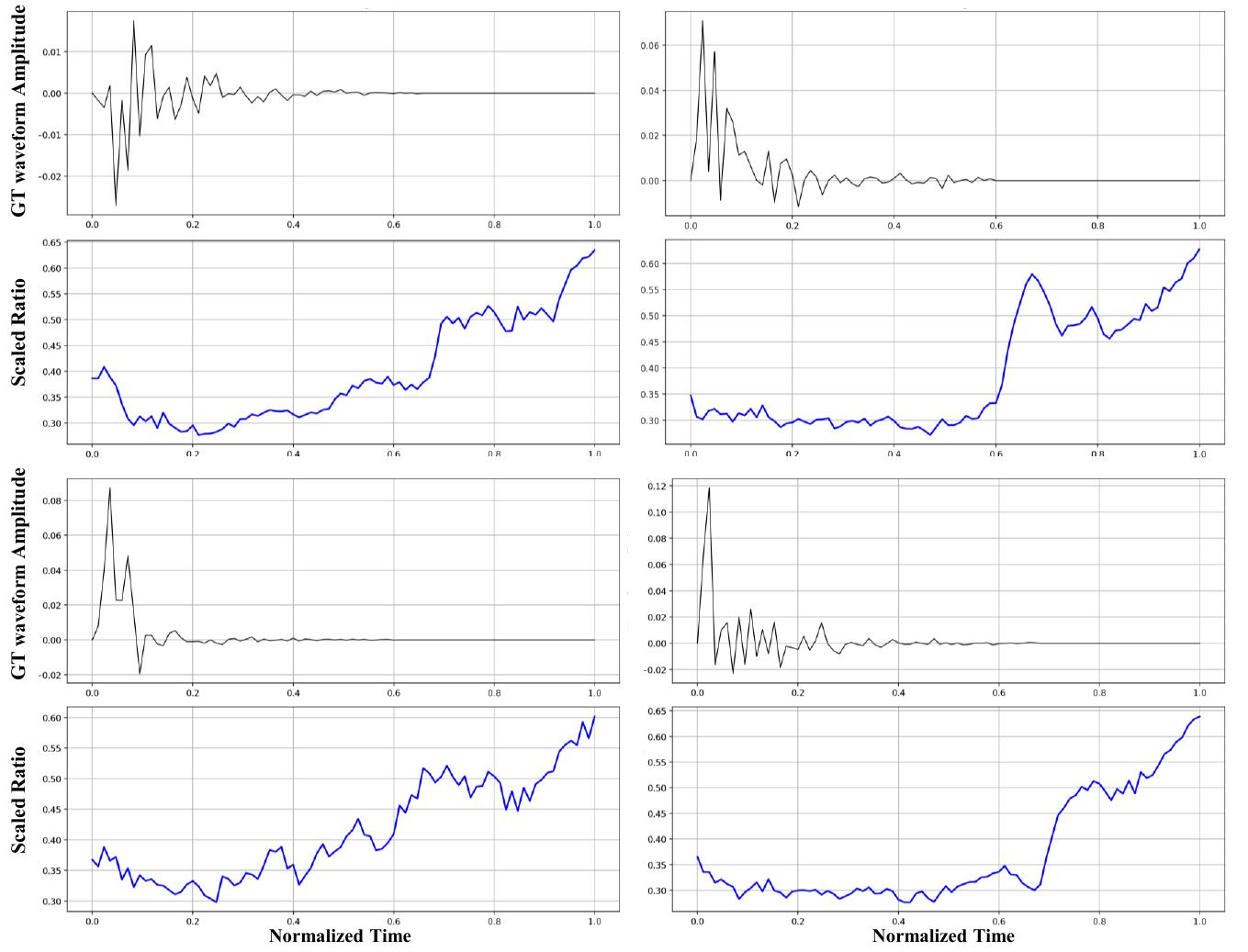}
  \vspace{-0.5cm}
  \caption{Visualization of the Neural Acoustic Scaling Module's adaptive behavior. The plots show ground-truth waveform amplitude (top row) and the scaling ratio $||\hat{f}_t||_2/||f_t||_2$ (bottom row) over normalized time. The scaling module learns to apply time-dependent transformations that vary between early reflections and late reverberation, adapting the features from temporally compressed simulations to match full-scale acoustic responses.}
  \label{fig:scaling_layer}
\end{figure*}

\subsection{RIR Visualization}
\label{sec:RIR_visualization}
We visualize the predicted RIRs under various source-microphone configurations in the largest scene of the SoundSpaces dataset, Apartment 1. This scene contains multiple interconnected rooms, allowing us to evaluate challenging setups where the source and microphone are positioned in different rooms. Even in a distant room separated by two doors, WavNAF accurately predicts the RIR, capturing the early-reflection spike characteristics more faithfully than competing methods.
\begin{figure*}[htp!]
  \centering
  \vspace{-0.2cm}
  \includegraphics[
    width=\textwidth,
    clip
  ]{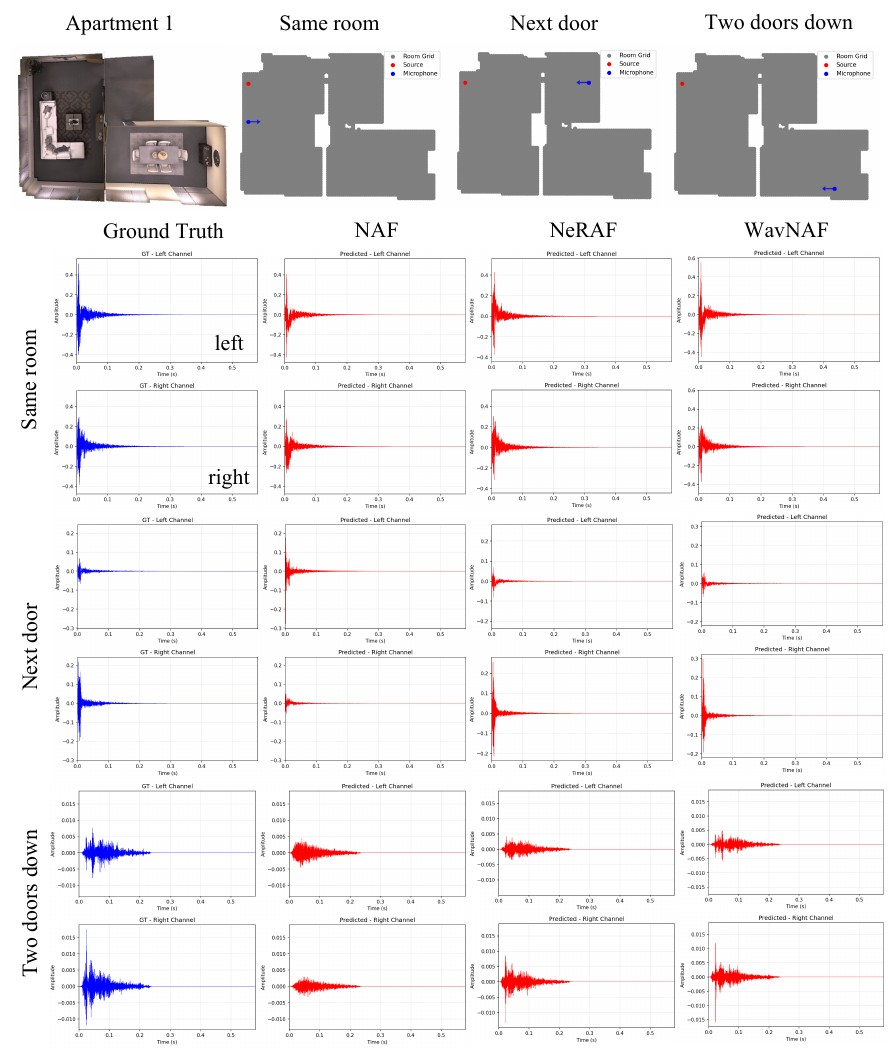}
  \vspace{-0.5cm}
  \caption{Predicted RIR visualization under various source-microphone configurations. Experiments are conducted in Apartment 1 of the SoundSpaces dataset. We visualize scenarios where the source and microphone are located in the same room as well as in different rooms. The farther and cross-room configurations are particularly challenging because the early part of the RIR involves multiple reflections through doors and walls. We compare WavNAF with NAF and NeRAF, and observe that WavNAF consistently outperforms both baselines across all settings. Notably, in distant room setups, WavNAF better preserves the early reflection spike characteristics, reflecting more accurate wave propagation behavior.}
  \label{fig:rir visualization}
\end{figure*}

\begin{figure*}[htp!]
  \centering
  \vspace{-0.2cm}
  \includegraphics[
    width=\textwidth,
    clip
  ]{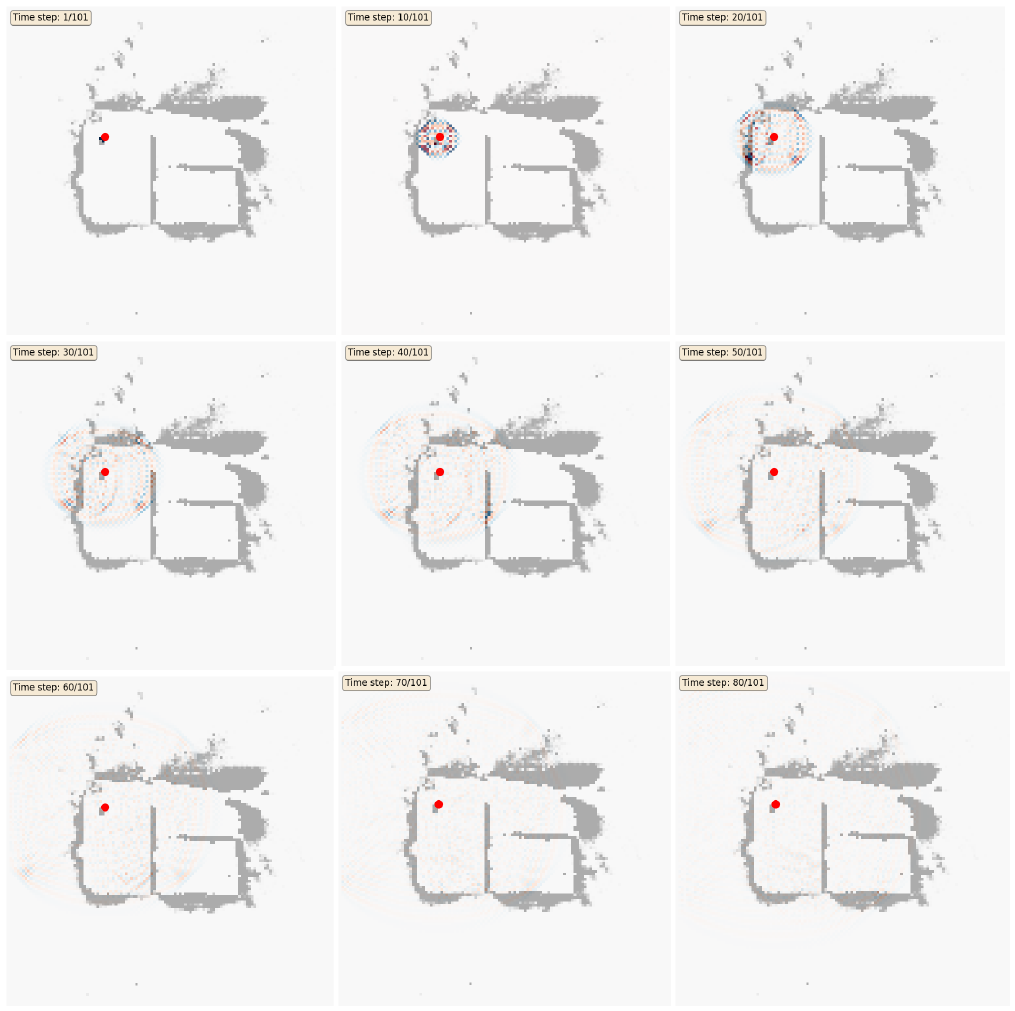}
  \vspace{-0.5cm}
  \caption{Visualization of simulated pressure maps. The source position is the same as in Figure~\ref{fig:rir visualization}.}
  \label{fig:sim_pressure_vis}
\end{figure*}

\begin{figure*}[htp!]
  \centering
  \vspace{-0.2cm}
  \includegraphics[
    width=\textwidth,
    clip
  ]{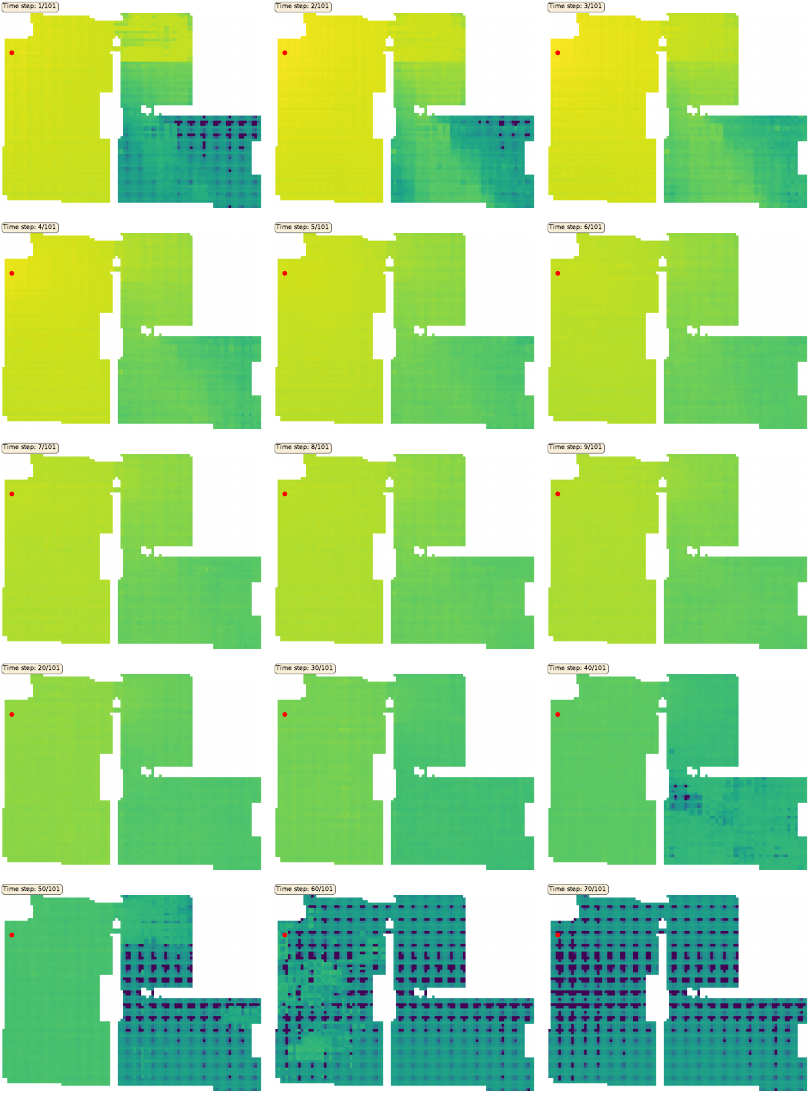}
  \vspace{-0.5cm}
  \caption{Visualization of loudness maps. The source position is the same as in Figure~\ref{fig:rir visualization}. The loudness map is obtained by fixing the source position and performing inference at all navigable points as receivers. }
  \label{fig:vis_loudness_map}
\end{figure*}

We additionally visualize the simulated pressure maps and the predicted loudness maps using the same source positions as in Figure~\ref{fig:rir visualization}. The loudness map is obtained by fixing the source position and performing inference at all navigable points as receivers.
As shown in Figures~\ref{fig:sim_pressure_vis} and ~\ref{fig:vis_loudness_map}, noticeable differences between the simulated pressure maps and the predicted loudness maps are expected because the pressure maps are low-fidelity probing signals, while the loudness maps are decoded predictions after feature extraction, neural scaling, and RIR supervision.

\subsection{Effect of source–microphone height differences}
\begin{figure*}[htp!]
  \centering
  \vspace{-0.2cm}
  \includegraphics[
    width=\textwidth,
    clip
  ]{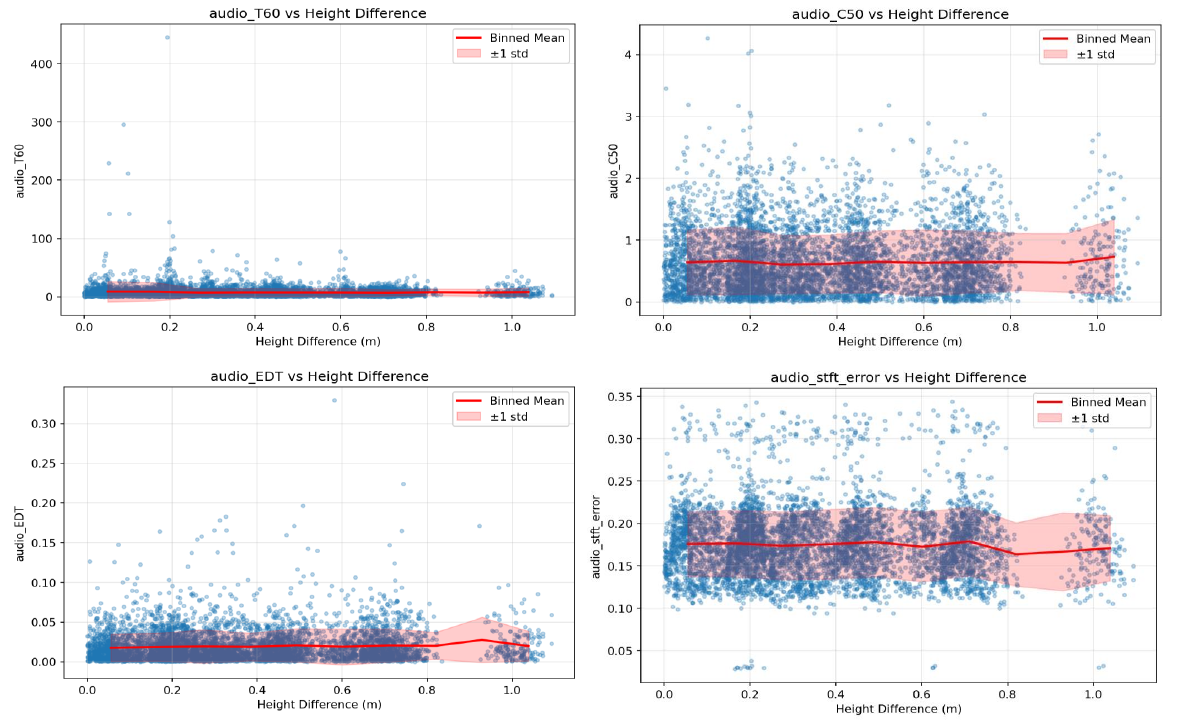}
  \vspace{-0.5cm}
  \caption{Performance distribution with respect to source–microphone height differences in the Furnished Room scene of the RAF dataset.}
  \label{fig:height_diff}
\end{figure*}

Figure~\ref{fig:height_diff} shows performance distribution with respect to source–microphone height differences in the Furnished Room scene of the RAF dataset.

\end{document}